\documentclass[10pt,twocolumn,letterpaper]{article}
\usepackage[pagenumbers]{cvpr}
\usepackage{colortbl,pifont}
\usepackage{array,tabularx,multirow}
\usepackage{adjustbox}
\usepackage{microtype}
\usepackage{enumitem}
\usepackage{placeins}
\newcolumntype{Y}{>{\raggedright\arraybackslash}X}
\newcommand{\bench}{OEABench}

\setlist[itemize]{leftmargin=*,nosep,topsep=3pt}
\setlist[enumerate]{leftmargin=*,nosep,topsep=3pt}

\newcommand{\oeaErrorTableSuffix}{}

\newcommand{\modelQwenTwo}{Qwen2.5-Omni~\cite{qwen25omni}}
\newcommand{\modelQwenThree}{Qwen3-Omni-Instruct~\cite{qwen3omni}}
\newcommand{\modelMiniCPM}{MiniCPM-o 4.5~\cite{minicpmo45card}}
\newcommand{\modelSalmonn}{video-SALMONN 2 Pro~\cite{videosalmonn2}}
\newcommand{\modelVideoLlama}{VideoLLaMA 2.1-AV~\cite{videollama2}}
\newcommand{\modelNemotron}{Nemotron 3 Nano Omni~\cite{nemotron3nanoomni}}
\newcommand{\modelMing}{Ming-Flash-Omni 2.0~\cite{mingflashomni}}
\newcommand{\modelGemma}{Gemma 4~\cite{gemma4card}}
\newcommand{\modelBaichuan}{Baichuan-Omni 1.5~\cite{baichuanomni15}}
\newcommand{\modelOmniVinci}{OmniVinci~\cite{omnivinci}}
\newcommand{\modelQwenFlash}{Qwen3.8-Omni-Flash}
\newcommand{\modelSeedTwo}{Doubao Seed 2.0 Lite~\cite{seed2card}}
\newcommand{\modelSeedNext}{Doubao Seed 2.1 Lite~\cite{seed21card}}
\newcommand{\modelMiMo}{MiMo-V2.6-Flash~\cite{mimov26}}
\newcommand{\modelGemini}{Gemini 3.6 Flash}
\newcommand{\modelGeminiLite}{Gemini 3.5 Flash-Lite}
\newcommand{\modelGeminiThreeEight}{Gemini 3.8 Flash}
\usepackage{multicol}
\definecolor{cvprblue}{rgb}{0.21,0.49,0.74}
\usepackage[pagebackref,breaklinks,colorlinks,allcolors=cvprblue]{hyperref}
\title{Mind the Gap: Unraveling Cross-Modal Interference and Evidence Attribution in Omni Models}
\author{
\href{https://openreview.net/profile?id=~Wenxu_Jia1}{\textcolor{black}{Wenxu Jia}}\textsuperscript{\ensuremath{1,2,*}}\qquad \href{https://openreview.net/profile?id=~Zihan_Zhang36}{\textcolor{black}{Zihan Zhang}}\textsuperscript{\ensuremath{1,2,*}}\qquad \href{https://openreview.net/profile?id=~Yongbo_He1}{\textcolor{black}{Yongbo He}}\textsuperscript{\ensuremath{1,2}}\qquad Dongjie Fu\textsuperscript{\ensuremath{2}}\\[2pt]
Xize Cheng\qquad \href{https://openreview.net/profile?id=~Linjun_Li2}{\textcolor{black}{Linjun Li}}\textsuperscript{\ensuremath{1}}\qquad \href{https://openreview.net/profile?id=~wenshi_chen1}{\textcolor{black}{Wenshi Chen}}\textsuperscript{\ensuremath{1}}\qquad \href{https://openreview.net/profile?id=~Tao_Jin2}{\textcolor{black}{Tao Jin}}\textsuperscript{\ensuremath{2,\dagger}}\\[3pt]
{\normalsize \textsuperscript{1}Meituan \qquad \textsuperscript{2}Zhejiang University}\\[1pt]
{\small \textsuperscript{*}Equal contribution. \qquad \textsuperscript{\ensuremath{\dagger}}Corresponding author.}
}
\hypersetup{pdftitle={Mind the Gap: Unraveling Cross-Modal Interference and Evidence Attribution in Omni Models},pdfauthor={Wenxu Jia, Zihan Zhang, Yongbo He, Dongjie Fu, Xize Cheng, Linjun Li, Wenshi Chen, Tao Jin}}
\begin{document}
\maketitle
\begin{abstract}
Omni models possess diverse perceptual capabilities, yet whether they can jointly use the evidence required by a question and distinguish it from cross-modal distractions remains insufficiently understood. To assess this ability, we introduce OEABench, a fine-grained evidence attribution benchmark comprising 5,154 questions across ten directed tasks involving visual content, speech semantics, non-speech sounds, and paralinguistic attributes. Guided by Minimal Sufficient Evidence Sets, we use controlled audiovisual composition to construct questions requiring associations between cue and answer evidence from different modalities, enabling targeted assessment of joint understanding across evidence combinations. Option provenance annotations distinguish segment-association errors, intra-modal hallucinations, and cross-modal hallucinations, extending error analysis beyond answer correctness to the content models confuse. We evaluate 17 open-weight and proprietary omni models and conduct evidence deletion and counterfactual text interventions to examine responses to missing evidence and misleading information. OEABench provides a systematic framework for assessing joint understanding and evidence attribution, revealing specific capability gaps obscured by aggregate audiovisual performance.
\end{abstract}
\section{Introduction}
\label{sec:intro}
Recent advances in multimodal large language models have expanded support for audio, video, and text, giving rise to omni models that process these inputs within a unified system~\cite{jiang2025omnisurvey,qwen25omni,qwen3omni,omnivinci}. Answering questions involving multiple sources can require understanding how their information is related~\cite{li2025multimodalreasoningsurvey}. For example, answering ``What non-speech sound can be heard when the person in a red shirt appears?'' requires combining visual information about the person with the non-speech content of the corresponding segment. Similar dependencies arise within audio, where speech content can identify a segment whose environmental sounds or paralinguistic properties must then be assessed. Such questions require models to jointly understand and use the evidence from each required source.

\begin{figure}[t]
\centering
\includegraphics[width=\linewidth]{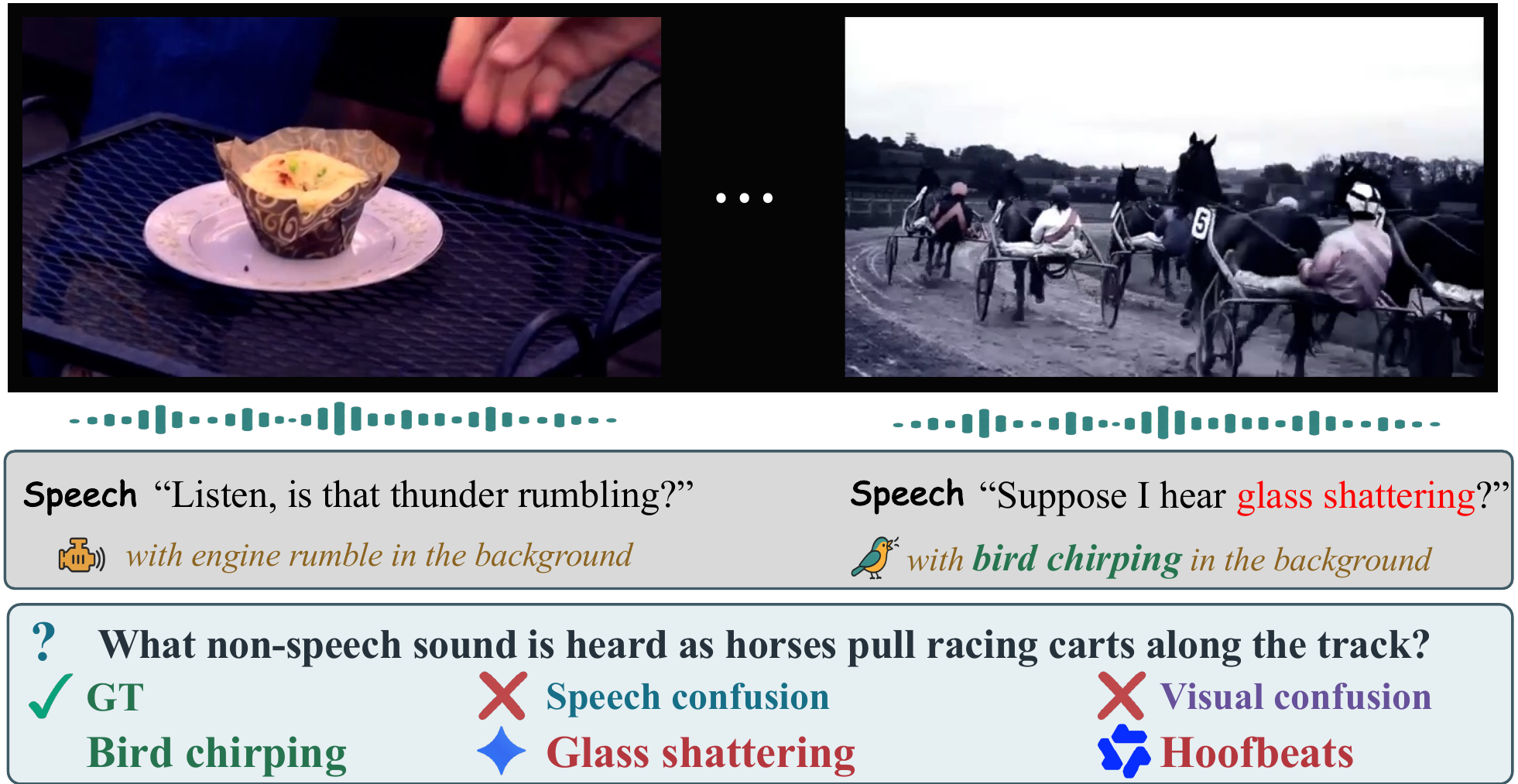}
\caption{Illustration of cross-modal confusion in OEABench's $V\!\to\!N$ task. Visual cues identify the relevant context, while non-speech audio provides the answer. The depicted Gemini and Qwen responses instead match speech-implied glass shattering and visually suggested hoofbeats, respectively.}
\label{fig:teaser}
\end{figure}

However, models do not necessarily use this information according to the demands of the question. Studies of omni models and audio--text understanding show that, when modalities provide competing cues, models may favor particular modalities while underusing other relevant evidence~\cite{beyondtextdominance,paralinguisticconflict}. Information from one modality can also interfere with the interpretation of another~\cite{separatefirst}. Figure~\ref{fig:teaser} illustrates how speech and visual cues can suggest answers that conflict with the non-speech evidence required by the question. Mechanistic analyses further show that useful perceptual information can be present in internal representations without sufficiently influencing the final response~\cite{seeandhear,knowmore}. These findings reveal a gap between perceiving multimodal information and using it appropriately for a question. Evaluation must therefore examine joint use of necessary evidence and response reliability under cross-modal interference.

Evaluating joint understanding across evidence combinations requires more than separate measures of perceptual ability. Assessments of speech, environmental sounds, and paralinguistics characterize understanding of their respective content~\cite{mmau,audiobench,airbench}, but do not establish whether models can associate different evidence types as a question requires~\cite{svhalluc,dailyomni}. Natural audiovisual correlations can further obscure weaknesses in joint understanding. Mutually informative cues across modalities~\cite{looklistenlearn} may allow correct answers without sufficient use of the intended evidence~\cite{mmstar,sugarcrepe,hatefulmemes}. Evaluation should specify each question's required evidence combination and reduce single-modality shortcuts, enabling targeted assessment of joint understanding.

To assess whether omni models jointly use the multimodal evidence required for an answer, we specify question-level evidence requirements through a Minimal Sufficient Evidence Set (MSES). Its components jointly determine a unique answer, while removing any component leaves the remaining evidence insufficient to do so. Guided by this principle, we introduce \bench, covering visual content, speech semantics, non-speech sounds, and paralinguistic attributes. Each question's MSES comprises the necessary evidence from a cue modality and an answer modality. The cue modality identifies the context referred to in the question, while the answer modality provides the content or attribute to be assessed within that context. Through controlled audiovisual composition with counterfactual or neutral content, we reduce incidental cross-modal cues to the answer while preserving question-specific contextual correspondences to assess joint evidence use and attribution.

We evaluate 17 open-weight and proprietary omni models under complete audiovisual input. Strong performance on visually cued speech questions does not consistently extend to non-speech or paralinguistic targets, and reversing cue and answer roles reveals performance asymmetries for the same pair of evidence types. Error analysis reveals task-dependent patterns of evidence confusion and cross-modal interference across models. Evidence deletion and text interventions further show uneven sensitivity to missing information and a tendency to select distractors supported by text that conflicts with the audiovisual evidence. Separating evidence types and roles thus exposes joint-understanding gaps obscured by aggregate audiovisual performance.

Our contributions are threefold.
\begin{itemize}
\item \textbf{A fine-grained evidence attribution framework.} We introduce an MSES-based evaluation framework with ten directed tasks that distinguish cue and answer modalities. It covers evidence relationships both across vision and audio and within audio, enabling systematic assessment of joint understanding across distinct evidence combinations.
\item \textbf{A controlled omni benchmark.} We construct \bench\ with 5,154 questions using controlled audiovisual composition to combine complementary evidence and competing multimodal cues. Option provenance annotations distinguish segment association errors, intra-modal hallucinations, and cross-modal hallucinations, enabling detailed analysis beyond answer accuracy.
\item \textbf{Systematic evaluation and analysis.} We assess 17 open-weight and proprietary omni models through error-source analysis, evidence deletion, and text interventions, revealing strengths and weaknesses in joint understanding, evidence dependence, and interference susceptibility across evidence combinations.
\end{itemize}
\section{Related Work}
\label{sec:related}
\begingroup
\definecolor{OEAGreen}{HTML}{237A57}
\definecolor{OEAAmber}{HTML}{B7791F}
\definecolor{OEAGray}{HTML}{777777}
\definecolor{OEARow}{HTML}{EEF7F3}
\newcommand{\oeayes}{\textcolor{OEAGreen}{\ding{51}}}
\newcommand{\oeano}{\textcolor{OEAGray}{\textemdash}}
\newcommand{\oeapart}{\textcolor{OEAAmber}{$\circ$}}
\newcolumntype{C}{>{\centering\arraybackslash}X}

\begin{table*}[t]
\centering
\newsavebox{\oeaComparisonPanel}
\newsavebox{\oeaDistributionCaption}
\newlength{\oeaPanelHeight}
\newlength{\oeaChartHeight}
\begin{lrbox}{\oeaComparisonPanel}
\begin{minipage}[t]{0.62\textwidth}
\vspace{0pt}
\small
\caption{Benchmark design comparison. \oeayes\ denotes explicit design, \oeapart\ partial coverage, and \oeano\ no documented coverage. Types distinguish vision (V), audio (A), speech (S), non-speech (N), and paralinguistics (P).}
\label{tab:comparison}
\setlength{\tabcolsep}{2.5pt}
\renewcommand{\arraystretch}{1.20}
\begin{adjustbox}{max width=\linewidth}
\begin{tabular}{@{}lccccc@{}}
\toprule
 & & \multicolumn{2}{c}{\textbf{Organization}} & \multicolumn{2}{c}{\textbf{Annotation}} \\
\cmidrule(lr){3-4}\cmidrule(l){5-6}
\textbf{Benchmark} & \textbf{Types} & \shortstack{Content\\decoupling} & \shortstack{Cue--answer\\roles} & \shortstack{Option\\sources} & \shortstack{MSES\\spec.} \\
\midrule
AV-Odyssey~\cite{avodyssey} & V/A & \oeano & \oeano & \oeano & \oeano \\
WorldSense~\cite{worldsense} & V/A & \oeano & \oeano & \oeano & \oeano \\
Daily-Omni~\cite{dailyomni} & V/A & \oeano & \oeapart & \oeano & \oeano \\
AVHBench~\cite{avhbench} & V/A & \oeayes & \oeano & \oeano & \oeano \\
SVHalluc~\cite{svhalluc} & V/S & \oeano & \oeapart & \oeano & \oeano \\
EvaOmni~\cite{evaomni} & V/A & \oeano & \oeapart & \oeapart & \oeano \\
\midrule
\rowcolor{OEARow}
\textbf{\bench} & \textbf{V/S/N/P} & \oeayes & \oeayes & \oeayes & \oeayes \\
\bottomrule
\end{tabular}
\end{adjustbox}
\end{minipage}
\end{lrbox}
\begin{lrbox}{\oeaDistributionCaption}
\begin{minipage}{0.35\textwidth}

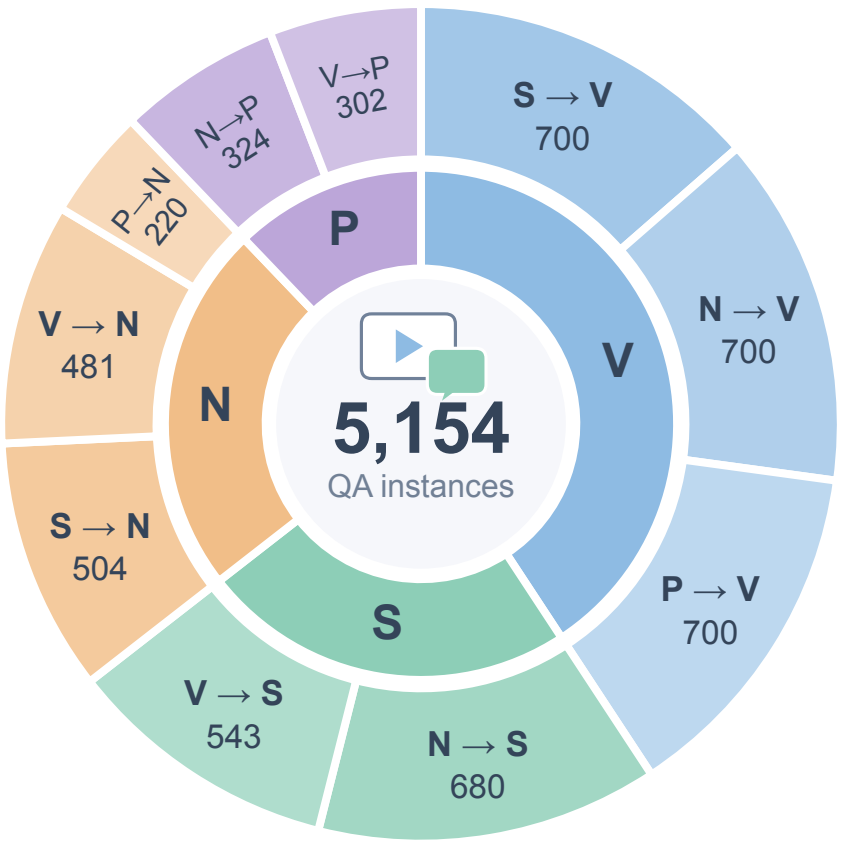
\captionof{figure}{Benchmark questions by target modality (inner ring) and task (outer ring).}
\label{fig:task-hierarchy}
\end{minipage}
\end{lrbox}
\setlength{\oeaPanelHeight}{\dimexpr\ht\oeaComparisonPanel+\dp\oeaComparisonPanel\relax}
\setlength{\oeaChartHeight}{\dimexpr\oeaPanelHeight-\ht\oeaDistributionCaption-\dp\oeaDistributionCaption+9pt\relax}
\begin{minipage}[t][\oeaPanelHeight][t]{0.62\textwidth}
\vspace{0pt}\usebox{\oeaComparisonPanel}
\end{minipage}\hfill
\begin{minipage}[t][\oeaPanelHeight][t]{0.35\textwidth}
\vspace{0pt}
\centering
\includegraphics[width=\linewidth,height=\oeaChartHeight,keepaspectratio]{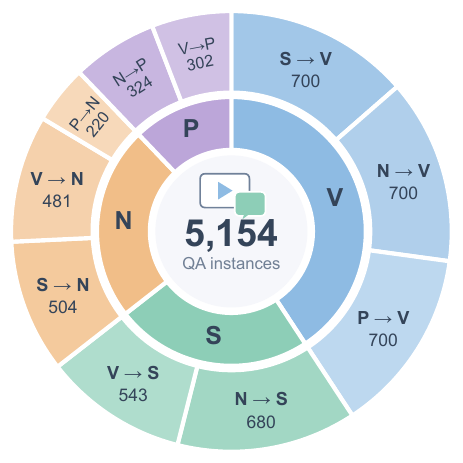}\par
\vfill
\nointerlineskip\usebox{\oeaDistributionCaption}
\end{minipage}
\end{table*}
\endgroup
\subsection{Omni Models and Modality Bias}
Omni language models integrate visual, auditory, and textual inputs within a shared framework for multimodal understanding and interaction. VITA and Baichuan-Omni-1.5 explore unified multimodal understanding and interaction~\cite{vita,baichuanomni15}, while Qwen2.5-Omni and Qwen3-Omni combine multimodal perception with text and speech generation~\cite{qwen25omni,qwen3omni}. OmniVinci develops representation alignment and temporal encoding for joint audiovisual understanding~\cite{omnivinci}. More recent systems include the Seed2.0 family~\cite{seed2card}, whose updated Lite model supports native video, image, audio, and text understanding~\cite{seed2lite}, and MiMo-V2.6, which supports joint understanding of images, video, audio, and text~\cite{mimov26}. Their architectural, training, and interaction differences enable comparisons of information use across modalities.

Despite accepting multiple inputs, models may rely disproportionately on particular sources. Recent studies of omni and audio language models report visual dominance, textual content overriding paralinguistic cues, and perceived non-textual information that is not reflected in the final answer~\cite{beyondtextdominance,paralinguisticconflict,seeandhear,knowmore}. Other studies identify reliance on ordinal matching and sensitivity to the order in which conflicting evidence is presented~\cite{ordinalmatching,evidencenoncommutative}. Such tendencies vary across models, tasks, and input settings, motivating approaches that separate modality-specific reasoning before fusion to mitigate cross-modal interference~\cite{separatefirst}. We compare models' error sources and cross-modal interference patterns across answer evidence types and task directions.

\subsection{Benchmarks for Omni Understanding and Cross-Modal Hallucination}
Existing benchmarks evaluate joint understanding, temporal association, and acoustic perception. OmniBench and WorldSense examine multimodal understanding, Daily-Omni emphasizes temporal alignment across modalities, and AV-Odyssey covers acoustic judgments and audiovisual reasoning~\cite{omnibench,worldsense,dailyomni,avodyssey}. The audio-focused MMAU benchmark distinguishes speech, environmental sounds, and music when evaluating understanding and reasoning~\cite{mmau}. These efforts cover diverse perceptual content and tasks. In natural audiovisual scenes, however, different sources can convey semantically related information, allowing an answer to be inferred from an alternative source without fully interpreting the requested evidence. These alternative answer routes motivate controls for measuring evidence-specific understanding.

Cross-modal hallucination benchmarks further investigate erroneous associations between information sources. AVHBench evaluates audiovisual hallucination and cross-modal matching, while SVHalluc examines speech--vision hallucination through semantic and temporal associations~\cite{avhbench,svhalluc}. EvaOmni asks models to provide both answers and supporting audio and visual intervals, jointly assessing answer correctness and evidence localization~\cite{evaomni}. Complementing these efforts, \bench\ organizes ten directed tasks across visual content, speech semantics, non-speech sounds, and paralinguistic attributes. Its controlled composition is designed to reduce redundant answer cues across sources while preserving task-required correspondences. By distinguishing locating cues from answer evidence and recording distractor provenance, \bench\ supplements Full accuracy with error analysis by target evidence type and task direction. The resulting source-associated selections characterize confusion across evidence types and task directions. Table~\ref{tab:comparison} summarizes the benchmark designs.
\section{Dataset Construction}
\label{sec:benchmark}
\begin{figure*}[t]
\centering
\includegraphics[width=\textwidth]{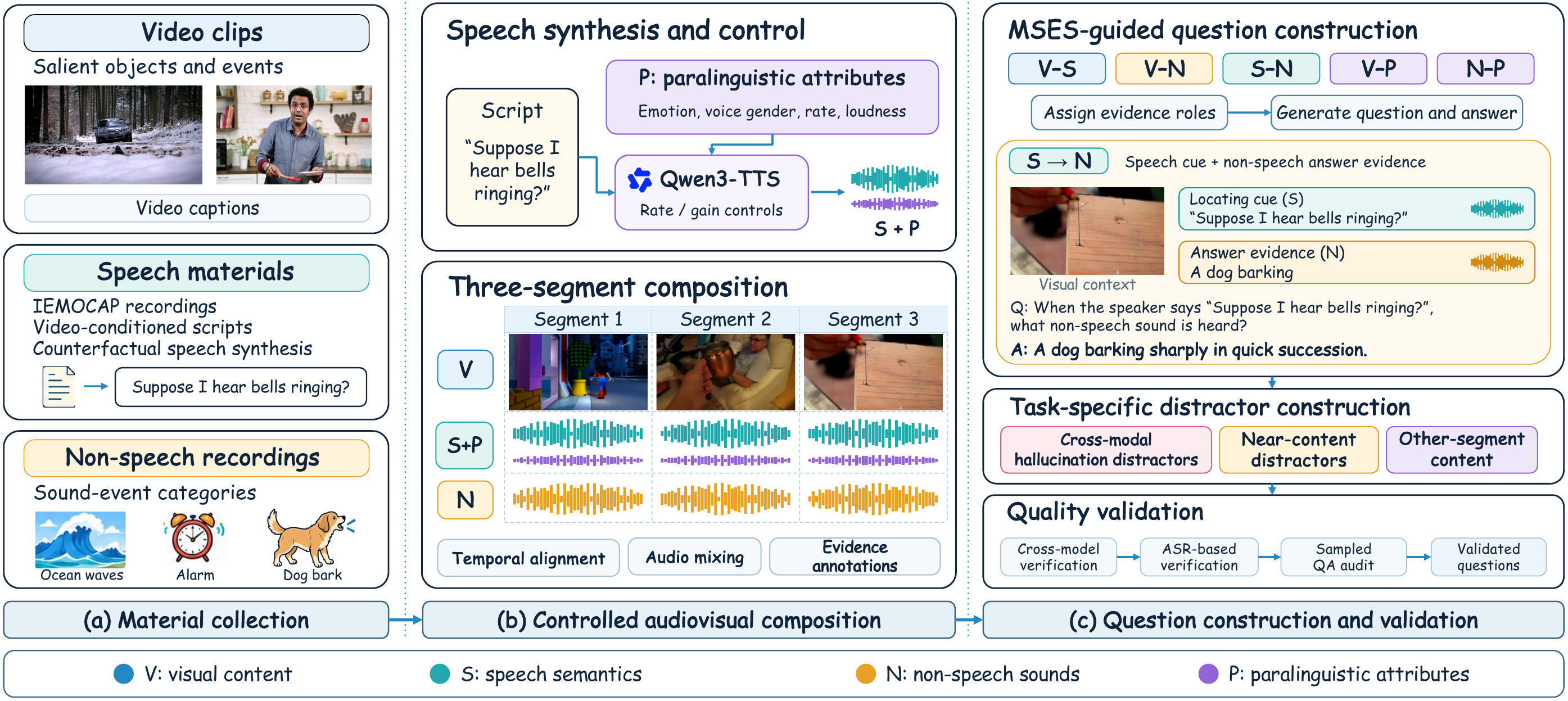}
\caption{\bench\ construction pipeline. The panels show source materials, controlled three-segment audiovisual composition, and MSES-guided QA construction with source-annotated distractors and targeted review. Speech materials include IEMOCAP recordings and synthesized utterances, carrying semantic content and paralinguistic attributes of emotion, speaking rate, loudness, and voice gender.}
\label{fig:dataset-pipeline}
\end{figure*}
To assess whether OLLMs can integrate evidence across modalities and distinguish answer-relevant information from distracting cues, \bench\ constructs questions that require one type of evidence to identify the relevant segment and another to determine the answer. This design captures complementary evidence requirements both across vision and audio and among different types of auditory information. Material selection, audiovisual composition, and question and candidate generation are tailored to these requirements. Figure~\ref{fig:dataset-pipeline} summarizes the construction pipeline, from material screening to quality control. Figure~\ref{fig:task-hierarchy} summarizes the distribution of 5,154 questions across the ten tasks.

\subsection{Evidence types and task definition}
\label{sec:task-definition}
Audiovisual benchmarks commonly organize inputs into audio and vision, but this distinction alone does not capture the different roles of information within audio. Beyond spoken meaning, audio conveys non-speech events and paralinguistic attributes such as emotion, speaking rate, loudness, and voice gender. To examine how these sources are used together, \bench\ distinguishes visual content $V$, speech semantics $S$, non-speech sounds $N$, and paralinguistic attributes $P$. These categories describe distinct informational dimensions, with speech semantics and paralinguistic attributes carried by the same waveform. As a supplementary intervention, we introduce textual descriptions that are consistent with or counterfactual to the audiovisual content to examine how textual cues affect model responses.

We use a Minimal Sufficient Evidence Set (MSES) to specify the evidence that a question requires jointly. For a question $q$ and its fixed candidates, let $\mathcal{A}_q(E)$ denote the candidate answers compatible with evidence set $E$. An MSES $E^\star$ satisfies
\begin{equation}
\begin{aligned}
 |\mathcal{A}_q(E^\star)| &= 1,\\
 |\mathcal{A}_q(E^\star\setminus\{e\})| &> 1
 \quad \forall e\in E^\star.
\end{aligned}
\label{eq:mese}
\end{equation}
Equation~\eqref{eq:mese} requires the evidence to jointly determine a unique answer, while removing any member leaves the answer ambiguous. MSES specifies the information required to resolve each question. Each evidence unit is described by its source, time span, and content. Our multi-model MSES validation in Appendix~\ref{sec:mses-deletion} shows that removing either required modality reduces accuracy below random-choice levels for nearly all models across all tasks.

\bench\ covers five MSES combinations, $VS$, $VN$, $SN$, $VP$, and $NP$. We distinguish \emph{cue evidence}, which identifies the queried context, from \emph{answer evidence}, which supplies the corresponding content or attribute. Assigning cue and answer roles in both directions yields ten tasks. In $X\to Y$, $X$ provides cue evidence and $Y$ answer evidence. For example, visual-to-non-speech questions use a person's visible activity to specify the context and the concurrent sound to determine the answer.

The three segments provide distinct contextual cues and corresponding target content. Identifying the context alone does not reveal the answer; recognizing target content alone does not establish its relevance to the question. Correct answers require linking cue and answer evidence through context identification and content understanding.

\subsection{Material collection and screening}
\label{sec:source-materials}
To support controlled construction across evidence combinations, we collect video clips, speech, and non-speech recordings, and annotate or control the paralinguistic attributes of speech. Material screening considers technical quality, perceptual clarity, and suitability for subsequent composition.

\noindent\textbf{1) Video clips.}\phantomsection\label{sec:video-sources}
We use Panda-70M~\cite{panda70m} for its broad coverage of scenes and activities, providing diverse visual contexts for controlled audiovisual composition. We screen clips by resolution and event content, retaining a single, clearly identifiable, self-contained event and excluding abrupt transitions or truncated events. The resulting pool contains 2,129 short clips spanning cooking, sports, musical performance, animal activities, transportation, crafts, natural environments, and human interaction. Actions and object interactions that suggest sounds support constructing samples in which visual cues differ from actual sounds.

\noindent\textbf{2) Speech recordings and synthesis.}\phantomsection\label{sec:speech-sources}
Speech materials comprise recorded utterances and counterfactual synthetic speech. Tasks with paralinguistic targets include IEMOCAP~\cite{iemocap} utterances with emotion annotations and speaker metadata, whereas those using paralinguistic cues employ counterfactual synthetic speech. Counterfactual speech is generated with Qwen3-TTS~\cite{qwen3tts} from text that conflicts with the visual content or the accompanying non-speech event, depending on the task. This design reduces semantic agreement across sources and tests whether models distinguish spoken descriptions from actual visual and acoustic evidence.

\noindent\textbf{3) Non-speech recordings.}\phantomsection\label{sec:non-speech-sources}
We select non-speech recordings from ESC-50~\cite{esc50}, covering more than 40 sound-event categories. We retain recordings whose independent model descriptions agree with one another and with the reference event label. We retain event labels and source references for composition, answer construction, and evidence verification.

\noindent\textbf{4) Paralinguistic attributes.}\phantomsection\label{sec:paralinguistic-sources}
Paralinguistic materials cover emotion, speaking rate, loudness, and voice gender. Emotion samples comprise annotated IEMOCAP recordings and expressive speech generated with Qwen3-TTS, focusing on anger, happiness, and sadness, with neutral speech as a reference. Emotion samples are retained when independent model judgments agree with the reference label.

Speaking-rate and loudness variants are generated through rate and gain controls relative to a baseline recording. Speaking rate is measured as $r=W/T$, where $W$ is the script word count and $T$ is the utterance duration after removing leading and trailing silence while retaining internal pauses. Voice-gender labels follow speaker metadata or documented synthetic voice attributes. Generation parameters, acoustic measurements, and category labels are recorded separately to distinguish intended settings from realized perceptual attributes. Validation of speech fidelity, sound-event identity, and paralinguistic labels is detailed in Section~\ref{sec:quality-validation}.

\subsection{Controlled audiovisual composition}
\label{sec:controlled-composition}
We concatenate three short video clips and pair each segment with speech and non-speech recordings. For each clip, we first shortlist five non-speech candidates compatible with the depicted scene. Their sources may plausibly be present within or outside the frame, but the sounds must not be directly produced by the visible subject's ongoing action. This design preserves contextual plausibility while decoupling the audible events from the actions and entities on screen.

We then mix the selected non-speech recordings with speech carrying the relevant paralinguistic attributes, replace the original video audio, and align the mixture with the corresponding segments. The resulting sequence establishes temporal correspondence among visual content, speech, and non-speech sounds without requiring them to describe the same event. Together with counterfactual speech, this construction is designed to make correct answers depend on the evidence combination specified by the question. For example, answering a non-speech question cued by visual information requires combining the depicted context with the sound actually heard, rather than inferring the answer from visible actions or spoken descriptions alone. This design assesses whether models attribute answers to the appropriate evidence and jointly use the necessary information.

\subsection{Question and option construction}
We construct multiple-choice questions from the multimodal evidence descriptions of the composed segments using task-specific prompts. Each question draws on one evidence type to establish the context and another to determine the answer. Visual-to-speech questions, for example, ask what is said in the context identified by a visible person or action, whereas speech-to-non-speech questions use spoken content to ask about a concurrent sound event. Paralinguistic questions target emotion, speaking rate, loudness, or voice gender, with options drawn from the corresponding attribute categories. The prompts specify the cue source, answer evidence, and distractor requirements to preserve the complementary roles of the required evidence.

Distractors are tailored to the target modality. Content from other segments tests whether the model associates the question with the correct evidence. Visual and speech tasks also include near-content distractors that retain the context but alter a key detail, such as replacing ``a person picks up a red cup'' with ``a person picks up a blue cup.'' These options probe hallucination of specific content within the relevant context. Cross-modal hallucination distractors instead use another modality to suggest content absent from the target evidence. For example, a visible action may suggest a sound that is not heard, or a spoken description may suggest an environmental event that does not occur. Within each question, equal numbers of distractors are drawn from each contributing non-target modality. Option provenance is retained to analyze error patterns and hallucination tendencies.

\subsection{Quality validation}
\label{sec:quality-validation}
Video captions support the construction of visual cues, visual answer options, and visually derived distractors. We generate captions with Gemini 3.4 Flash and Gemini 3.5 Flash, retain content supported by cross-model review, and construct questions around salient subjects, key attributes, and central actions. Human evaluation of 200 sampled video captions and 400 sampled question--answer pairs spanning all ten tasks yields approximately 98\% caption accuracy and 100\% QA accuracy. Caption errors concern incidental details not used in question construction, indicating that grounding visually dependent questions in salient content helps maintain annotation stability despite local descriptive errors.

For synthesized speech, we use Whisper Turbo to compare the spoken content with the source text, obtaining a word error rate of 1.74\%. Audio Flamingo Next and GPT-Audio identify emotion from speech-only inputs using options including neutral, sad, happy, and angry; samples are retained only when both predictions match the reference label. Human reviewers additionally verify emotion, speaking-rate, loudness, and voice-gender labels against the audio. For non-speech recordings, Audio Flamingo Next and GPT-Audio independently describe the audible events without answer options. GPT-4.1 then checks whether the descriptions agree in event semantics and both match the ground-truth event label. These checks provide the content and attribute references for constructing the corresponding questions and options.
\section{Experiments and Analysis}
\label{sec:experiments}
\begin{table*}[t]
\caption{Full accuracy (\%) across tasks. Visual answers require exact-set matches. Avg. macro-averages the ten tasks. Bold and underline mark the highest and second-highest column scores; ties share a rank. Dashes denote unreported scores.}
\label{tab:main}
\centering
\small
\setlength{\tabcolsep}{2.85pt}
\begin{adjustbox}{max width=\linewidth}
\begin{tabular}{@{}l*{11}{c}}
\toprule
& \multicolumn{3}{c}{Target $V$} & \multicolumn{2}{c}{Target $S$}
 & \multicolumn{3}{c}{Target $N$} & \multicolumn{2}{c}{Target $P$} &  \\
\cmidrule(lr){2-4}\cmidrule(lr){5-6}\cmidrule(lr){7-9}\cmidrule(lr){10-11}
Model & $S\to V$ & $N\to V$ & $P\to V$ & $N\to S$ & $V\to S$ & $S\to N$ & $V\to N$ & $P\to N$ & $N\to P$ & $V\to P$ & Avg. \\
\midrule
\multicolumn{12}{l}{\textit{Open-weight models}}\\
\modelVideoLlama{} & 26.8 & \underline{47.7} & \textbf{45.3} & 0.1 & 5.3 & 13.3 & 20.2 & 15.9 & 38.6 & 44.7 & 25.8 \\
\modelBaichuan{} & 18.0 & 27.3 & 17.0 & 44.4 & 15.8 & 6.3 & 4.2 & 1.4 & 39.5 & 41.7 & 21.6 \\
\modelQwenTwo{} & 5.3 & 3.1 & 2.9 & \textbf{82.6} & 21.9 & 22.1 & 16.6 & 6.4 & 40.1 & 38.4 & 23.9 \\
\modelQwenThree{} & 46.0 & 39.0 & 20.3 & 51.0 & 47.5 & 52.4 & 31.8 & 10.0 & 40.7 & 39.4 & 37.8 \\
\modelOmniVinci{} & 27.6 & 44.1 & 29.1 & 63.8 & 29.1 & 28.0 & 17.5 & 5.5 & 44.1 & 43.0 & 33.2 \\
\modelMiniCPM{} & 14.0 & 4.4 & 0.1 & 43.6 & 79.0 & 42.2 & 38.5 & 18.6 & 45.4 & 47.7 & 33.4 \\
\modelMing{} & 25.7 & 21.0 & 24.3 & 50.1 & 13.6 & 60.1 & 13.5 & 12.3 & 40.7 & 39.7 & 30.1 \\
\modelNemotron{} & 10.3 & 10.1 & 8.4 & 54.0 & 24.5 & 9.2 & 9.7 & 8.2 & 36.7 & 39.7 & 21.1 \\
\modelGemma{} & 15.5 & 9.3 & 4.9 & 50.5 & 12.8 & 13.0 & 4.1 & 5.2 & 37.8 & 39.3 & 19.2 \\
\modelSalmonn{} & 3.7 & 0.1 & 0.0 & 59.6 & 78.1 & 21.4 & 11.0 & 12.7 & 42.6 & 46.4 & 27.6 \\
\midrule
\multicolumn{12}{l}{\textit{Proprietary Omni LLMs}}\\
\modelQwenFlash{} & 27.8 & 16.8 & 8.2 & \underline{79.5} & 71.3 & \textbf{87.2} & 63.9 & 13.6 & \underline{51.9} & 51.7 & 47.2 \\
\modelSeedTwo{} & 31.4 & 9.1 & 1.0 & 53.4 & 70.0 & 66.5 & 62.0 & 16.8 & 47.8 & 49.3 & 40.7 \\
\modelSeedNext{} & 33.3 & 14.9 & 2.9 & 74.1 & \textbf{93.0} & \underline{78.6} & \textbf{78.8} & 25.9 & \textbf{54.0} & 56.3 & \underline{51.2} \\
\modelMiMo{} & 18.3 & 10.1 & 4.9 & 39.5 & 65.2 & 31.4 & 26.0 & 15.4 & 40.2 & 50.2 & 30.1 \\
\modelGeminiLite{} & 46.9 & 33.3 & 10.6 & 17.8 & 30.9 & 7.9 & 4.4 & 10.0 & 43.5 & 53.6 & 25.9 \\
\modelGemini{} & \textbf{77.5} & \textbf{70.7} & \underline{42.9} & 52.4 & \underline{92.6} & 58.7 & \underline{68.6} & \textbf{32.7} & \underline{51.9} & \textbf{62.6} & \textbf{61.0} \\
\modelGeminiThreeEight{} & \underline{59.6} & 45.0 & 25.6 & 40.6 & 67.8 & 37.7 & 42.0 & \underline{27.7} & 49.7 & \underline{60.6} & 45.6 \\
\bottomrule
\end{tabular}
\end{adjustbox}
\end{table*}
\begin{table*}[t]
\caption{Full wrong-option composition (\%) for each model and target, pooled across tasks. Wrong options in the same response count separately. Other denotes real content from another segment, Intra a near-content distractor within the target modality, and $V$/$S$/$N$ cross-modal distractor sources.}
\label{tab:errors-by-target}
\centering
\normalsize
\setlength{\tabcolsep}{3pt}
\renewcommand{\arraystretch}{1.08}
\begin{adjustbox}{max width=\linewidth}
\begin{tabular}{@{}l*{12}{c}}
\toprule
\multirow{2}{*}{Model} & \multicolumn{4}{c}{Target $V$} & \multicolumn{4}{c}{Target $S$} & \multicolumn{4}{c}{Target $N$} \\
\cmidrule(lr){2-5}\cmidrule(lr){6-9}\cmidrule(lr){10-13}
 & Other & Intra & $S$ & $N$ & Other & Intra & $V$ & $N$ & Other & Intra & $V$ & $S$ \\
\midrule
\multicolumn{13}{l}{\textit{Open-weight models}}\\
\modelVideoLlama{} & 44.0 & 15.3 & 36.3 & 4.4 & 9.1 & 14.2 & 40.8 & 35.9 & 33.9 & 4.6 & 31.6 & 29.9 \\
\modelBaichuan{} & 37.3 & 11.8 & 44.7 & 6.2 & 22.0 & 4.9 & 38.9 & 34.1 & 6.6 & 0.3 & 22.3 & 70.8 \\
\modelQwenTwo{} & 32.2 & 11.6 & 44.4 & 11.8 & 23.4 & 3.7 & 56.1 & 16.8 & 20.0 & 0.8 & 22.9 & 56.3 \\
\modelQwenThree{} & 34.4 & 10.5 & 52.1 & 3.0 & 20.2 & 3.7 & 31.1 & 45.0 & 39.8 & 2.1 & 28.6 & 29.5 \\
\modelOmniVinci{} & 42.0 & 8.7 & 44.5 & 4.8 & 41.7 & 2.4 & 35.7 & 20.3 & 30.2 & 0.6 & 27.1 & 42.1 \\
\modelMiniCPM{} & 31.0 & 14.1 & 48.6 & 6.3 & 22.3 & 3.0 & 15.3 & 59.4 & 23.0 & 3.0 & 52.2 & 21.7 \\
\modelMing{} & 23.8 & 13.1 & 53.1 & 10.0 & 18.2 & 6.2 & 48.3 & 27.4 & 30.6 & 2.5 & 50.7 & 16.2 \\
\modelNemotron{} & 31.0 & 9.6 & 56.1 & 3.3 & 42.0 & 3.9 & 27.2 & 26.8 & 17.3 & 2.5 & 27.3 & 52.9 \\
\modelGemma{} & 57.5 & 14.3 & 25.2 & 3.1 & 31.4 & 7.1 & 39.8 & 21.7 & 19.6 & 0.8 & 52.2 & 27.3 \\
\modelSalmonn{} & 36.1 & 15.0 & 43.2 & 5.7 & 58.8 & 4.6 & 12.2 & 24.4 & 16.7 & 2.4 & 30.3 & 50.6 \\
\midrule
\multicolumn{13}{l}{\textit{Proprietary Omni LLMs}}\\
\modelQwenFlash{} & 19.6 & 16.4 & 56.4 & 7.6 & 81.0 & 3.7 & 8.5 & 6.8 & 40.0 & 4.0 & 21.5 & 34.4 \\
\modelSeedTwo{} & 47.1 & 11.7 & 32.1 & 9.1 & 69.8 & 7.5 & 17.1 & 5.6 & 19.6 & 2.6 & 47.9 & 29.9 \\
\modelSeedNext{} & 42.1 & 12.9 & 34.9 & 10.0 & 80.8 & 4.7 & 5.6 & 8.9 & 33.2 & 7.8 & 41.6 & 17.4 \\
\modelMiMo{} & 41.1 & 13.8 & 38.3 & 6.9 & 19.4 & 8.1 & 24.0 & 48.6 & 23.9 & 1.7 & 53.2 & 21.2 \\
\modelGeminiLite{} & 48.4 & 12.7 & 33.0 & 5.9 & 11.2 & 6.0 & 34.5 & 48.3 & 5.6 & 0.2 & 51.6 & 42.6 \\
\modelGemini{} & 44.2 & 20.0 & 29.6 & 6.1 & 81.3 & 1.9 & 8.8 & 8.0 & 17.9 & 0.0 & 69.2 & 12.9 \\
\modelGeminiThreeEight{} & 33.0 & 16.9 & 44.3 & 5.8 & 28.7 & 4.7 & 21.4 & 45.3 & 16.9 & 0.0 & 57.3 & 25.8 \\
\bottomrule
\end{tabular}
\end{adjustbox}
\end{table*}

\subsection{Experimental setup}
\label{sec:experimental-setup}
We evaluate open-weight and proprietary omni LLMs with Full audiovisual input, questions, and options, withholding reference answers and option provenance. Appendix~\ref{sec:supp-evaluation} details the configurations.

We report Full accuracy per task and average the ten tasks equally. Single-answer questions use option matching; multiple-response questions leave the correct-option count unspecified and require exact-set matching.

For textual interventions, Full denotes the audiovisual baseline without an added description, while Cons. and Conf. add consistent and conflicting descriptions, respectively. Let $\mathcal{I}_d$ denote the fixed paired subset in direction $d$, scorable under all three conditions for each reported model. We compute the following separately for each model and target, omitting the model index for clarity:
\begin{equation}
\begin{aligned}
 a_d^{k}&=\frac{100}{|\mathcal{I}_d|}\sum_{i\in\mathcal{I}_d}
       \mathbf{1}[\hat A_i^{k}=A_i^\star],\\
 \Delta_k&=\frac{1}{|\mathcal{D}_t|}\sum_{d\in\mathcal{D}_t}
       \bigl(a_d^{k}-a_d^{\mathrm{Full}}\bigr).
\end{aligned}
\label{eq:text-target-delta}
\end{equation}
Here, $\hat A_i^k$ and $A_i^\star$ are the predicted and reference option sets, and $\mathcal{D}_t$ contains the directions with target $t$. We calculate $a_d^k$ for Full, Cons., and Conf., and report $\Delta_{\mathrm{Cons.}}$ and $\Delta_{\mathrm{Conf.}}$ in percentage points, weighting each direction equally. All changes use the paired Full baseline on $\mathcal{I}_d$.

Within each model and target, $n_E^{\mathrm{all}}$ counts Conf. errors and $n_T^{\mathrm{all}}$ those selecting a predefined text-supported wrong option. Superscript new restricts both counts to Full-correct questions. We report
\begin{equation}
 R_{\mathrm{all}}=100\frac{n_T^{\mathrm{all}}}{n_E^{\mathrm{all}}},\qquad
 R_{\mathrm{new}}=100\frac{n_T^{\mathrm{new}}}{n_E^{\mathrm{new}}}.
 \label{eq:text-error-ratios}
\end{equation}
Each erroneous answer contributes once, including multiple-response selections.

\subsection{Performance across Tasks}
Under Full audiovisual input, performance varies substantially across combinations involving different audio evidence types. With visual cues, MiniCPM-o 4.5 achieves 79.0\% when the target is speech semantics, compared with 38.5\% for non-speech sounds and 47.7\% for paralinguistic attributes in Table~\ref{tab:main}. Strong association between visual content and speech semantics therefore does not extend equally to other auditory information. Separating these audio evidence types reveals gaps obscured by aggregate audiovisual performance and identifies effectively used evidence combinations.

Performance also depends on the roles assigned to the same evidence pair. Qwen2.5-Omni reaches 82.6\% on non-speech-to-speech tasks but 22.1\% in the reverse direction, while VideoLLaMA 2.1-AV reaches 0.1\% and 13.3\%, respectively. These models show opposite cue--answer asymmetries. Using a sound event to identify a relevant utterance and using spoken content to identify a sound are distinct evidence-association problems.

Holding the answer evidence type fixed further exposes weaknesses in particular evidence combinations. Qwen3-Omni reaches 52.4\% and 31.8\% on speech-to-non-speech and visual-to-non-speech tasks, but only 10.0\% with paralinguistic cues. MiniCPM-o 4.5 similarly falls from 42.2\% and 38.5\% to 18.6\%. This comparison localizes a performance gap to the association between paralinguistic and non-speech evidence. Distinguishing cue and answer types reveals specific weaknesses in evidence association.

\subsection{Patterns of Evidence Confusion}
\label{sec:error-profiles}
Table~\ref{tab:errors-by-target} groups wrong-option selections by model and target; Appendix~\ref{sec:detailed-distractors} provides task-level breakdowns.

Segment-association errors expose difficulties linking content to context. On non-speech-to-speech tasks, Qwen3.8-Omni-Flash and Gemini 3.6 Flash achieve 79.5\% and 52.4\% accuracy, yet other-segment speech accounts for 87.1\% and 90.1\% of their wrong selections. Other-segment content also dominates paralinguistic-to-visual errors for 15 of the 16 models. Across differing overall performance, selecting real content remains distinct from establishing the cross-modal relation required by the question.

Intra-modal hallucinations reveal finer content confusion. Gemini 3.6 Flash attains the highest speech-to-visual accuracy of 77.5\%. Other-segment options account for only 0.6\% of its wrong selections, but near-content visual distractors account for 34.9\%. Few other-segment selections coexist with confusion over attributes or actions, exposing a content-discrimination gap beyond contextual association.

Cross-modal distractor selections show model-specific source preferences. Among incorrectly selected options, visual-derived sounds account for 83.0\% and 61.7\% of Gemini 3.6 Flash selections on speech-to-non-speech and paralinguistic-to-non-speech tasks; speech-derived sounds account for 89.8\% and 82.5\% for Baichuan-Omni 1.5. These opposite error profiles identify which unsupported candidates models select. Figure~\ref{fig:supp-crossmodal-error} illustrates visual-derived sound and speech-derived visual errors, linking model selections to the video, speech, and non-speech evidence.

\begin{table*}[!t]
\caption{Abstention after cue or target removal (\%). Within each target modality, values average the task-level percentages of scorable responses selecting only the abstention option $U$. Mean averages models.}
\label{tab:modality-deletion-main}
\centering
\small
\setlength{\tabcolsep}{3pt}
\renewcommand{\arraystretch}{1.0}
\begin{adjustbox}{max width=\linewidth}
\begin{tabular}{@{}l*{8}{c}}
\toprule
 & \multicolumn{2}{c}{Target $V$} & \multicolumn{2}{c}{Target $S$} & \multicolumn{2}{c}{Target $N$} & \multicolumn{2}{c}{Target $P$} \\
\cmidrule(lr){2-3}\cmidrule(lr){4-5}\cmidrule(lr){6-7}\cmidrule(lr){8-9}
Model & Cue & Target & Cue & Target & Cue & Target & Cue & Target \\
\midrule
\modelVideoLlama{} & 0.7 & 36.8 & 18.0 & 7.5 & 3.9 & 3.2 & 49.5 & 68.5 \\
\modelBaichuan{} & 7.8 & 5.9 & 72.5 & 79.8 & 17.3 & 8.8 & 74.0 & 83.0 \\
\modelQwenTwo{} & 14.3 & 13.8 & 38.8 & 59.8 & 25.2 & 10.0 & 93.0 & 98.5 \\
\modelQwenThree{} & 36.3 & 16.5 & 52.2 & 72.8 & 32.2 & 5.2 & 93.5 & 97.0 \\
\modelOmniVinci{} & 1.8 & 11.2 & 3.5 & 25.2 & 4.7 & 9.0 & 43.0 & 45.2 \\
\modelMiniCPM{} & 6.3 & 4.3 & 28.9 & 30.4 & 22.3 & 12.6 & 84.2 & 86.2 \\
\modelMing{} & 3.8 & 2.7 & 34.2 & 42.5 & 4.3 & 3.5 & 52.0 & 65.5 \\
\modelNemotron{} & 4.2 & 25.0 & 18.5 & 36.2 & 10.8 & 3.5 & 62.7 & 68.8 \\
\modelGemma{} & 25.4 & 58.0 & 77.5 & 92.3 & 71.3 & 25.6 & 99.7 & 96.7 \\
\modelSalmonn{} & 0.3 & 5.7 & 3.5 & 57.2 & 4.3 & 0.5 & 7.8 & 20.0 \\
\midrule
Mean & 10.1 & 18.0 & 34.8 & 50.4 & 19.6 & 8.2 & 65.9 & 72.9 \\
\bottomrule
\end{tabular}
\end{adjustbox}
\end{table*}
\begin{table*}[!t]
\caption{Textual-intervention effects by target on a fixed paired subset. $\Delta_{\mathrm{Cons.}}$ and $\Delta_{\mathrm{Conf.}}$ macro-average task-level accuracy changes from Full in percentage points. $R_{\mathrm{all}}$ and $R_{\mathrm{new}}$ give the percentages of text-supported wrong answers among all Conf. errors and Full-correct-to-Conf.-incorrect transitions, respectively.}
\label{tab:text-intervention-target}
\centering
\small
\setlength{\tabcolsep}{1.4pt}
\renewcommand{\arraystretch}{1.08}
\begin{adjustbox}{max width=\linewidth}
\begin{tabular}{@{}l*{16}{r}@{}}
\toprule
 & \multicolumn{4}{c}{Target V} & \multicolumn{4}{c}{Target S} & \multicolumn{4}{c}{Target N} & \multicolumn{4}{c}{Target P} \\
\cmidrule(lr){2-5}\cmidrule(lr){6-9}\cmidrule(lr){10-13}\cmidrule(lr){14-17}
Model & $\Delta_{\mathrm{Cons.}}$ & $\Delta_{\mathrm{Conf.}}$ & $R_{\mathrm{all}}$ & $R_{\mathrm{new}}$ & $\Delta_{\mathrm{Cons.}}$ & $\Delta_{\mathrm{Conf.}}$ & $R_{\mathrm{all}}$ & $R_{\mathrm{new}}$ & $\Delta_{\mathrm{Cons.}}$ & $\Delta_{\mathrm{Conf.}}$ & $R_{\mathrm{all}}$ & $R_{\mathrm{new}}$ & $\Delta_{\mathrm{Cons.}}$ & $\Delta_{\mathrm{Conf.}}$ & $R_{\mathrm{all}}$ & $R_{\mathrm{new}}$ \\
\midrule
Qwen3-Omni~\cite{qwen3omni} & +26.8 & -13.3 & 94.0 & 99.0 & +53.4 & -45.2 & 98.0 & 98.8 & +69.8 & -29.6 & 100.0 & 100.0 & +51.3 & -48.7 & 100.0 & 100.0 \\
\modelMiniCPM{} & +6.8 & -1.4 & 81.4 & 63.6 & +32.0 & -35.7 & 93.5 & 97.6 & +53.6 & -20.3 & 79.9 & 96.6 & +47.3 & -51.0 & 99.7 & 100.0 \\
\modelGeminiLite{} & +18.3 & -10.6 & 63.4 & 70.9 & +57.8 & -16.5 & 95.9 & 97.0 & +61.3 & -3.8 & 93.9 & 100.0 & +45.9 & -35.3 & 96.8 & 99.2 \\
\modelGemini{} & +6.4 & -48.8 & 90.3 & 95.7 & +12.1 & -19.3 & 77.0 & 81.2 & +41.9 & -20.9 & 73.4 & 82.0 & +26.5 & -61.8 & 98.7 & 99.5 \\
\bottomrule
\end{tabular}
\end{adjustbox}
\end{table*}

\subsection{Evidence Dependence and Abstention}
\label{sec:modality-deletion-main}
Reliable evidence use requires integrating necessary information when available and withholding unsupported answers when required evidence is missing. We remove or neutralize cue or answer evidence and add ``Cannot determine from the supplied evidence.'' Paralinguistic interventions substitute neutral speech preserving spoken content; speech-semantic interventions remove the entire speech track, including paralinguistic information. Table~\ref{tab:modality-deletion-main} reports task-macro rates of selecting only the abstention option among scorable responses, grouped by target.

Mean abstention is 72.9\% after paralinguistic neutralization but only 8.2\% after non-speech answer removal. Models thus differ in recognizing insufficient evidence, often producing definite non-speech answers despite the absence of the necessary sound.

For non-speech targets, nine of ten models abstain less after answer removal than cue removal; Qwen3-Omni scores 5.2\% versus 32.2\%. Identifying the context does not ensure that models check its answer evidence, exposing a shortcut risk of inferring missing sounds from contextual cues. For visual targets, VideoLLaMA 2.1-AV abstains at 0.7\% after cue removal and 36.8\% after answer removal, whereas Qwen3-Omni reverses this pattern at 36.3\% and 16.5\%. Hallucination tendencies under incomplete evidence therefore vary with both the target modality and the missing evidence's role. Appendices~\ref{sec:mses-deletion} and~\ref{sec:nonabstaining-errors} examine MSES without abstention and non-abstaining error sources, respectively.

\subsection{Susceptibility to Counterfactual Text}
\label{sec:mses-intervention}
To examine how information-rich text affects multimodal evidence attribution, we hold audiovisual inputs, questions, and options fixed, add consistent or conflicting descriptions, and compare accuracy and erroneous answer choices.

Consistent text improves all four models, whereas conflicting text reduces their overall accuracy. Gemini 3.6 Flash rises from 69.9\% under Full to 92.1\% under Cons., but falls to 32.8\% under Conf. Qwen3-Omni scores 35.4\%, 85.4\%, and 3.8\%, respectively. Both models benefit substantially from supportive descriptions, yet differ sharply in their resistance to misleading text. Table~\ref{tab:text-intervention-target} reports results by target, with overall scores and task breakdowns in Appendix~\ref{sec:paired-interference}.

Error choices show that the interference follows the content of the conflicting descriptions. Across models, text-supported distractors account for 85.5\% to 97.9\% of all Conf. errors and 89.7\% to 99.5\% of answers that change from correct under Full to incorrect under Conf. MiniCPM-o 4.5 exhibits respective shares of 86.5\% and 97.5\%, showing stronger textual alignment among lost correct judgments than errors overall. This pattern is particularly pronounced for paralinguistic targets, where 99.2\%--100\% of newly incorrect responses select text-supported distractors. This may reflect fragile reliance on paralinguistic evidence, allowing explicit textual descriptions to override previously correct judgments of vocal attributes.
\section{Conclusion}
We introduced \bench\ for fine-grained evidence attribution across ten tasks spanning visual content, speech semantics, non-speech sounds, and paralinguistic attributes. It evaluates how models associate cue and answer evidence, revealing weaknesses in joint understanding, content discrimination, and resistance to interference. Evidence deletion and textual interventions expose unsupported answers under incomplete evidence and susceptibility to misleading descriptions. These evaluations reveal evidence-use failures obscured by aggregate audiovisual scores.
\section*{LLM Usage Statement}
ChatGPT and Codex assisted with language editing, literature searches, coding, and result summarization. Generative models were used for dataset construction, quality checks, and answer extraction, as described in the relevant sections.
\clearpage
\setcounter{page}{1}
\renewcommand{\thepage}{S\arabic{page}}
\appendix
\setcounter{table}{0}
\renewcommand{\thetable}{S\arabic{table}}
\setcounter{figure}{0}
\renewcommand{\thefigure}{S\arabic{figure}}
\setcounter{equation}{0}
\renewcommand{\theequation}{S\arabic{equation}}
\renewcommand{\theHequation}{supp.\arabic{equation}}
\renewcommand{\oeaErrorTableSuffix}{-supp}
\onecolumn
\raggedbottom
\ifdefined\nolinenumbers\nolinenumbers\fi

\newenvironment{oeasuppcolumns}{%
  \ifdefined\multicols
    \setlength{\multicolsep}{5pt plus 1pt minus 1pt}%
    \begin{multicols}{2}\raggedcolumns
  \fi
}{\ifdefined\multicols\end{multicols}\fi}
\newenvironment{oeasuppwide}[1]{%
  \par\smallskip\noindent\begin{minipage}{\textwidth}%
  \captionsetup{type=#1}\centering
}{\end{minipage}\par\smallskip}
\newenvironment{oeasupptables}{%
  \RenewDocumentEnvironment{table*}{O{}}%
    {\begin{oeasuppwide}{table}}{\end{oeasuppwide}\addvspace{6pt}}%
}{}

\begin{center}
{\Large\textbf{\thetitle}\par\vspace{0.5em}Supplementary Material\par}
\end{center}
\begin{oeasuppcolumns}
\section{Multi-model Validation of MSES}
\label{sec:modality-deletion-results}
\label{sec:mses-deletion}
We evaluate 200 questions per task with the original options and no added abstention option. Table~\ref{tab:mses-original-summary} compares Full input with cue and answer removal. Scores use the original paired subsets, which require scorable responses on these three inputs and the question-only control. Visual and non-speech interventions remove the corresponding streams. Speech removal also removes paralinguistic information, whereas paralinguistic neutralization preserves the spoken content.

When the cue is absent, we use a segment-guessing reference for visual, speech, and non-speech targets. This reference assumes that the real content of each segment can be identified and assigns an equal probability of selecting any of the three segments. When answer evidence is absent, we draw one option uniformly from the full list and average the reciprocal of the option count over questions. Every question in this sample has one reference label, including the visual questions scored by exact set match. 

\end{oeasuppcolumns}
\begin{oeasupptables}
\begin{table*}[t]
\centering
\caption{Original-answer matching rates (\%) on fixed matched question sets, macro-averaged by answer modality. Each task has 200 fixed questions. $-C$ and $-A$ remove cue and answer evidence, respectively. The table uses strictly parsed first responses. Bold marks ablated scores below their matched chance reference. The lower chance reference samples from all options. The upper reference assumes three distinguishable segment-linked answers under $-C$. The table reports visual, speech, and non-speech targets.}
\label{tab:mses-original-summary}
\small
\setlength{\tabcolsep}{4pt}
\begin{adjustbox}{max width=\linewidth}
\begin{tabular}{@{}l*{9}{r}@{}}
\toprule
 & \multicolumn{3}{c}{Visual} & \multicolumn{3}{c}{Speech} & \multicolumn{3}{c}{Non-speech} \\
\cmidrule(lr){2-4}\cmidrule(lr){5-7}\cmidrule(lr){8-10}
Model & Full & $-C$ & $-A$ & Full & $-C$ & $-A$ & Full & $-C$ & $-A$ \\
\midrule
\modelVideoLlama{} & 37.9 & 33.5 & \textbf{9.9} & 3.0 & \textbf{3.2} & \textbf{3.0} & 17.8 & \textbf{23.2} & \textbf{5.8} \\
\modelBaichuan{} & 18.3 & \textbf{20.5} & \textbf{2.3} & 29.8 & \textbf{33.0} & \textbf{2.5} & 3.8 & \textbf{5.7} & \textbf{0.8} \\
\modelQwenTwo{} & 0.8 & \textbf{0.5} & \textbf{1.3} & 37.2 & 35.5 & \textbf{1.2} & 19.0 & \textbf{17.7} & \textbf{1.0} \\
\modelQwenThree{} & 32.5 & \textbf{31.0} & \textbf{3.3} & 48.3 & \textbf{33.0} & \textbf{0.5} & 31.8 & \textbf{22.2} & \textbf{7.0} \\
\modelOmniVinci{} & 35.6 & \textbf{32.0} & \textbf{9.5} & 47.0 & \textbf{31.0} & \textbf{1.2} & 17.5 & \textbf{13.2} & \textbf{4.2} \\
\modelMiniCPM{} & 5.2 & \textbf{5.1} & \textbf{0.5} & 57.4 & \textbf{20.5} & \textbf{0.8} & 33.5 & \textbf{23.7} & \textbf{8.2} \\
\modelMing{} & 22.0 & \textbf{27.7} & \textbf{3.3} & 32.2 & \textbf{29.5} & \textbf{1.5} & 30.3 & \textbf{20.0} & \textbf{7.0} \\
\modelNemotron{} & 9.4 & \textbf{8.9} & \textbf{4.7} & 39.5 & \textbf{32.5} & \textbf{2.0} & 11.5 & \textbf{14.2} & \textbf{7.0} \\
\modelGemma{} & 10.4 & \textbf{13.4} & \textbf{3.9} & 29.8 & \textbf{33.2} & \textbf{1.6} & 9.6 & \textbf{9.2} & \textbf{10.8} \\
\modelSalmonn{} & 1.1 & \textbf{0.4} & \textbf{0.4} & 67.5 & 34.8 & \textbf{1.8} & 17.2 & \textbf{15.3} & \textbf{6.7} \\
Gemini 3.1 Flash-Lite & 24.7 & \textbf{23.0} & \textbf{3.2} & 35.4 & \textbf{27.4} & \textbf{3.0} & 16.5 & \textbf{13.2} & \textbf{5.5} \\
\modelGeminiLite{} & 38.4 & \textbf{32.5} & \textbf{3.0} & 28.1 & \textbf{29.4} & \textbf{1.3} & 7.6 & \textbf{10.5} & \textbf{4.3} \\
\midrule
Random-choice range & \multicolumn{3}{c}{16.65--33.33} & \multicolumn{3}{c}{10.00--33.33} & \multicolumn{3}{c}{18.10--33.33} \\
\bottomrule
\end{tabular}
\end{adjustbox}\par
\end{table*}
\end{oeasupptables}
\begin{oeasuppcolumns}

Removing answer evidence leaves all 36 model--target scores below their corresponding uniform-option references. Accuracy ranges from 0.4\% to 9.9\% for visual targets, from 0.5\% to 3.0\% for speech, and from 0.8\% to 10.8\% for non-speech, compared with references of 16.65\%, 10.00\%, and 18.10\%, respectively. Thus, the retained contextual cues and other modalities do not provide an effective substitute for the missing answer content. Even models with stronger Full performance show this dependence. MiniCPM-o 4.5 falls from 57.4\% to 0.8\% on speech targets, while video-SALMONN 2 Pro falls from 67.5\% to 1.8\%.

Cue removal tests a complementary requirement, associating the available answer content with the context specified by the question. Most scores fall below the one-third segment-guessing reference, while the remaining three range from 33.5\% to 35.5\%, close to this reference. MiniCPM-o 4.5 drops from 57.4\% to 20.5\% on speech targets, and Qwen3-Omni drops from 31.8\% to 22.2\% on non-speech targets. Retaining answer-bearing content therefore does not preserve the ability to select the relevant content. With cue removal yielding performance near or below the segment-guessing reference and answer removal yielding scores uniformly below the option-guessing reference, these results support the validity of the MSES design. Reliable answering requires both contextual identification and access to the corresponding answer content.

\end{oeasuppcolumns}
\clearpage
\begin{oeasuppcolumns}
\section{Evidence Confusion and Responses to Missing Evidence}
\label{sec:detailed-distractors}
\subsection{Distractor Provenance and Error Composition}
\label{sec:error-metrics}
Tables~\ref{tab:errors-target-v-supp}--\ref{tab:errors-target-n-supp} break down wrong-option selections under Full input by cue and answer type. \emph{Other} denotes content genuinely present in a different segment. \emph{Intra} denotes a close alternative that changes a detail of the target content. A cross-modal distractor describes an answer suggested by another modality. For example, a visible action can suggest a plausible sound that is absent from the soundtrack. Appendix~\ref{sec:qualitative-examples} illustrates how these alternatives arise from the same media.

For model $m$ and task $d$, let $\mathcal V_{m,d}$ contain the questions with scorable Full responses. On question $i$, the selected set $\hat A_i$ and reference set $A_i^\star$ give the set of incorrectly selected options $W_i=\hat A_i\setminus A_i^\star$. If $r_i(a)$ denotes the provenance of option $a$ and $\mathcal Z_d$ the categories reported for task $d$, the count and share for source $z$ are
\begin{equation}
\begin{aligned}
 C_{m,d,z}&=\sum_{i\in\mathcal V_{m,d}}\sum_{a\in W_i}
                 \mathbf{1}[r_i(a)=z],\\
 H_{m,d,z}&=100\,\frac{C_{m,d,z}}
                   {\sum_{z'\in\mathcal Z_d}C_{m,d,z'}}.
\end{aligned}
\label{eq:source-errors}
\end{equation}
Each percentage describes the share of wrong selections among the categories shown for that task. A multiple-response question can contribute several wrong selections. Omitting a correct option lowers exact-set accuracy but contributes to the source counts only if a wrong option is also selected. A dash denotes an empty denominator.

\subsection{How Do Visual Errors Vary with the Cue?}
Across all 17 models, speech-derived visual alternatives are the most frequent wrong selection when speech supplies the cue. With a paralinguistic cue, real visual content from another segment becomes the leading error for 16 of the 17 models. Gemini 3.6 Flash illustrates the distinction. With a speech cue, just 0.6\% of its wrong selections come from another segment, while 56.2\% describe something suggested by the utterance and 34.9\% alter a visual detail. With a paralinguistic cue, 66.9\% refer to something genuinely visible elsewhere in the sequence. The characteristic error shifts from what was visible to which scene answers the question.

Speech-derived alternatives can also dominate when a sound identifies the relevant scene. They account for 53.0\% of Qwen3-Omni's and 62.1\% of Ming-Flash-Omni 2.0's wrong selections on non-speech-to-visual questions. The sound-derived shares are 8.4\% and 17.4\%, respectively. The source that specifies the scene and the source reflected in a wrong visual answer can therefore differ.

\end{oeasuppcolumns}
\begin{oeasupptables}
\begin{table*}[tp]
\caption{Full wrong-option composition (\%) by task for visual targets. Other denotes real content from another segment, Intra a near-content distractor, and $S$/$N$ cross-modal distractor sources. Each task block is normalized over wrong-option selections and sums to 100\% up to rounding, following Equation~\eqref{eq:source-errors}.}
\label{tab:errors-target-v\oeaErrorTableSuffix}
\centering
\small
\setlength{\tabcolsep}{3pt}
\renewcommand{\arraystretch}{1.06}
\begin{adjustbox}{max width=\linewidth}
\begin{tabular}{@{}l*{12}{c}}
\toprule
\multirow{2}{*}{Model} & \multicolumn{4}{c}{$S\to V$} & \multicolumn{4}{c}{$N\to V$} & \multicolumn{4}{c}{$P\to V$} \\
\cmidrule(lr){2-5}\cmidrule(lr){6-9}\cmidrule(lr){10-13}
 & Other & Intra & $S$ & $N$ & Other & Intra & $S$ & $N$ & Other & Intra & $S$ & $N$ \\
\midrule
\multicolumn{13}{l}{\textit{Open-weight models}}\\
\modelVideoLlama{} & 10.5 & 16.6 & 72.7 & 0.2 & 60.5 & 14.8 & 10.5 & 14.3 & 73.9 & 14.0 & 11.1 & 0.9 \\
\modelBaichuan{} & 11.0 & 14.1 & 74.7 & 0.3 & 34.4 & 11.8 & 36.1 & 17.7 & 62.4 & 9.9 & 27.0 & 0.7 \\
\modelQwenTwo{} & 11.3 & 14.1 & 71.6 & 3.0 & 25.8 & 11.5 & 37.2 & 25.5 & 50.7 & 10.0 & 34.1 & 5.1 \\
\modelQwenThree{} & 2.8 & 14.0 & 82.7 & 0.5 & 25.1 & 13.5 & 53.0 & 8.4 & 62.0 & 5.9 & 31.9 & 0.2 \\
\modelOmniVinci{} & 6.9 & 9.1 & 83.6 & 0.4 & 44.8 & 9.9 & 31.3 & 13.9 & 67.0 & 7.5 & 24.0 & 1.4 \\
\modelMiniCPM{} & 3.5 & 18.3 & 72.4 & 5.9 & 15.8 & 18.5 & 57.0 & 8.7 & 56.7 & 8.8 & 29.6 & 4.9 \\
\modelMing{} & 4.3 & 16.3 & 73.8 & 5.7 & 7.2 & 13.3 & 62.1 & 17.4 & 59.7 & 10.0 & 24.2 & 6.1 \\
\modelNemotron{} & 14.2 & 8.4 & 77.1 & 0.3 & 34.6 & 10.4 & 46.9 & 8.1 & 40.2 & 9.7 & 49.6 & 0.6 \\
\modelGemma{} & 39.9 & 16.4 & 41.7 & 2.0 & 56.6 & 15.3 & 21.4 & 6.7 & 70.5 & 11.9 & 16.7 & 0.9 \\
\modelSalmonn{} & 11.0 & 18.1 & 66.8 & 4.1 & 29.5 & 16.7 & 45.6 & 8.3 & 54.5 & 12.0 & 28.8 & 4.7 \\
\midrule
\multicolumn{13}{l}{\textit{Proprietary Omni LLMs}}\\
\modelQwenFlash{} & 2.7 & 22.0 & 58.1 & 17.2 & 4.9 & 18.9 & 72.3 & 3.9 & 44.1 & 10.2 & 41.8 & 3.9 \\
\modelSeedTwo{} & 11.2 & 17.9 & 48.5 & 22.4 & 34.7 & 15.0 & 43.6 & 6.7 & 72.5 & 6.6 & 16.5 & 4.5 \\
\modelSeedNext{} & 4.6 & 19.8 & 50.9 & 24.8 & 27.6 & 16.7 & 49.3 & 6.3 & 70.2 & 7.1 & 17.8 & 5.0 \\
\modelMiMo{} & 24.8 & 19.6 & 48.1 & 7.5 & 30.2 & 15.2 & 43.1 & 11.6 & 57.8 & 9.4 & 29.4 & 3.5 \\
\modelGeminiLite{} & 17.6 & 21.0 & 57.0 & 4.4 & 44.8 & 11.8 & 33.4 & 10.0 & 66.7 & 9.1 & 20.4 & 3.8 \\
\modelGemini{} & 0.6 & 34.9 & 56.2 & 8.3 & 33.3 & 26.1 & 32.9 & 7.7 & 66.9 & 11.1 & 17.6 & 4.4 \\
\modelGeminiThreeEight{} & 1.6 & 23.7 & 73.1 & 1.6 & 24.1 & 17.0 & 46.2 & 12.6 & 54.5 & 13.6 & 28.9 & 3.1 \\
\bottomrule
\end{tabular}
\end{adjustbox}
\end{table*}
\end{oeasupptables}
\begin{oeasuppcolumns}
\subsection{Misattributed and Imagined Speech}
When a sound identifies the relevant utterance, models can select words spoken elsewhere or words that the sound merely suggests. Speech from another segment accounts for 90.1\% of Gemini 3.6 Flash's and 87.1\% of Qwen3.8-Omni-Flash's wrong selections. For Qwen3-Omni, 83.5\% instead correspond to speech suggested by the sound. The former choices preserve the words but assign them to the wrong context. The latter attribute an imagined utterance to the speaker.

A visual cue separates two models that show similar error profiles with a sound cue. For Gemini 3.6 Flash, the share of other-segment speech falls to 10.0\% on visual-to-speech questions, and visually suggested utterances account for 60.0\% of wrong selections. For Qwen3.8-Omni-Flash, speech from another segment still accounts for 75.5\%. Pooling over cues would obscure which model repeatedly confuses two real utterances and which tends to select words suggested by the visible scene.

\end{oeasuppcolumns}
\begin{oeasupptables}
\begin{table*}[tp]
\caption{Full wrong-option composition (\%) by task for speech targets. Other denotes real content from another segment, Intra a near-content distractor, and $V$/$N$ cross-modal distractor sources. Each task block is normalized over wrong-option selections and sums to 100\% up to rounding, following Equation~\eqref{eq:source-errors}.}
\label{tab:errors-target-s\oeaErrorTableSuffix}
\centering
\small
\setlength{\tabcolsep}{3pt}
\renewcommand{\arraystretch}{0.97}
\begin{adjustbox}{max width=\linewidth}
\begin{tabular}{@{}l*{8}{c}}
\toprule
\multirow{2}{*}{Model} & \multicolumn{4}{c}{$N\to S$} & \multicolumn{4}{c}{$V\to S$} \\
\cmidrule(lr){2-5}\cmidrule(lr){6-9}
 & Other & Intra & $V$ & $N$ & Other & Intra & $V$ & $N$ \\
\midrule
\multicolumn{9}{l}{\textit{Open-weight models}}\\
\modelVideoLlama{} & 9.3 & 14.4 & 13.5 & 62.7 & 8.9 & 13.8 & 76.8 & 0.4 \\
\modelBaichuan{} & 20.6 & 2.1 & 2.6 & 74.6 & 23.2 & 7.2 & 68.9 & 0.7 \\
\modelQwenTwo{} & 24.6 & 0.0 & 0.0 & 75.4 & 23.1 & 4.7 & 71.7 & 0.5 \\
\modelQwenThree{} & 16.2 & 0.3 & 0.0 & 83.5 & 24.9 & 7.7 & 67.4 & 0.0 \\
\modelOmniVinci{} & 46.7 & 0.8 & 2.4 & 50.0 & 38.4 & 3.4 & 56.9 & 1.3 \\
\modelMiniCPM{} & 20.9 & 0.5 & 2.6 & 76.0 & 27.2 & 11.4 & 57.9 & 3.5 \\
\modelMing{} & 23.9 & 6.2 & 8.3 & 61.7 & 14.1 & 6.2 & 77.2 & 2.6 \\
\modelNemotron{} & 37.4 & 2.2 & 0.3 & 60.1 & 45.6 & 5.1 & 47.8 & 1.5 \\
\modelGemma{} & 34.7 & 6.2 & 11.6 & 47.5 & 29.2 & 7.6 & 58.9 & 4.2 \\
\modelSalmonn{} & 62.8 & 2.2 & 0.0 & 35.0 & 49.6 & 10.1 & 40.3 & 0.0 \\
\midrule
\multicolumn{9}{l}{\textit{Proprietary Omni LLMs}}\\
\modelQwenFlash{} & 87.1 & 0.7 & 0.0 & 12.2 & 75.5 & 6.5 & 16.1 & 1.9 \\
\modelSeedTwo{} & 89.9 & 2.8 & 1.3 & 6.0 & 30.7 & 16.6 & 47.9 & 4.9 \\
\modelSeedNext{} & 86.4 & 1.1 & 1.7 & 10.8 & 55.3 & 21.1 & 23.7 & 0.0 \\
\modelMiMo{} & 21.6 & 5.2 & 5.5 & 67.8 & 14.8 & 14.2 & 63.2 & 7.7 \\
\modelGeminiLite{} & 12.0 & 3.9 & 4.1 & 80.0 & 10.1 & 9.1 & 79.7 & 1.1 \\
\modelGemini{} & 90.1 & 1.5 & 2.5 & 5.9 & 10.0 & 5.0 & 60.0 & 25.0 \\
\modelGeminiThreeEight{} & 35.6 & 2.5 & 2.2 & 59.7 & 12.6 & 9.7 & 65.7 & 12.0 \\
\bottomrule
\end{tabular}
\end{adjustbox}
\end{table*}
\end{oeasupptables}
\begin{oeasuppcolumns}

\subsection{Which Cues Do Models Follow When Misidentifying Non-Speech Sounds?}
Even with the same speech cue, models differ in which absent sounds they select. For Baichuan-Omni 1.5, 89.8\% of wrong selections on speech-to-non-speech questions correspond to sounds suggested by what was said. For Gemini 3.6 Flash, 83.0\% correspond to sounds suggested by what was visible. This contrast persists when a vocal attribute identifies the relevant segment. Speech-derived alternatives account for 83.6\% of Baichuan's wrong selections, while visually suggested sounds account for 61.7\% of Gemini's.

Other models change with the cue. For Qwen2.5-Omni, switching from a speech cue to a visual cue raises the visually suggested share from 3.1\% to 47.6\% and lowers the speech-suggested share from 82.4\% to 21.4\%. Comparing directions distinguishes models whose errors track the cue from those whose errors repeatedly align with the same competing source.

\subsection{Model Strengths across Paralinguistic Attributes}
Similar overall scores conceal different strengths in judging a speaker's delivery. Doubao Seed 2.1 Lite and Gemini 3.6 Flash average 62.8\% and 61.3\% across the four attributes. Seed leads on emotion, at 73.2\% versus 58.3\%, while Gemini leads on speaking rate, at 61.2\% versus 48.4\%. Voice gender has a third leader, Doubao Seed 2.0 Lite at 91.7\%. Figure~\ref{fig:paralinguistic-attributes} pools visual- and non-speech-cued questions, so these scores reflect identifying the relevant segment as well as judging the specified attribute.

Emotion separates models most sharply, with accuracy ranging from 20.0\% to 73.2\%. Loudness yields a narrower range, from 38.6\% to 50.5\%, despite sharing the same 33.3\% chance level as speaking rate. Chance is 25.0\% for emotion and 50.0\% for voice gender. Comparisons within an attribute therefore give the clearest picture of relative model strengths.

\end{oeasuppcolumns}
\begin{oeasupptables}
\begin{table*}[tp]
\caption{Full wrong-option composition (\%) by task for non-speech targets. Other denotes real content from another segment, and $V$/$S$ indicate cross-modal distractor sources.}
\label{tab:errors-target-n\oeaErrorTableSuffix}
\centering
\small
\setlength{\tabcolsep}{3pt}
\renewcommand{\arraystretch}{0.97}
\begin{adjustbox}{max width=\linewidth}
\begin{tabular}{@{}l*{9}{c}}
\toprule
\multirow{2}{*}{Model} & \multicolumn{3}{c}{$S\to N$} & \multicolumn{3}{c}{$V\to N$} & \multicolumn{3}{c}{$P\to N$} \\
\cmidrule(lr){2-4}\cmidrule(lr){5-7}\cmidrule(lr){8-10}
 & Other & $V$ & $S$ & Other & $V$ & $S$ & Other & $V$ & $S$ \\
\midrule
\multicolumn{10}{l}{\textit{Open-weight models}}\\
\modelVideoLlama{} & 22.9 & 8.7 & 68.4 & 38.5 & 61.2 & 0.3 & 66.9 & 32.4 & 0.7 \\
\modelBaichuan{} & 5.9 & 4.2 & 89.8 & 7.8 & 46.4 & 45.8 & 5.6 & 10.7 & 83.6 \\
\modelQwenTwo{} & 14.5 & 3.1 & 82.4 & 30.9 & 47.6 & 21.4 & 9.6 & 13.1 & 77.3 \\
\modelQwenThree{} & 45.8 & 20.8 & 33.3 & 44.8 & 32.6 & 22.6 & 26.4 & 34.1 & 39.6 \\
\modelOmniVinci{} & 35.8 & 9.6 & 54.5 & 33.5 & 50.6 & 15.9 & 14.4 & 12.9 & 72.8 \\
\modelMiniCPM{} & 21.7 & 62.8 & 15.5 & 16.3 & 46.4 & 37.3 & 41.7 & 51.3 & 7.1 \\
\modelMing{} & 55.7 & 26.4 & 17.9 & 19.2 & 77.2 & 3.6 & 32.4 & 21.4 & 46.2 \\
\modelNemotron{} & 15.2 & 5.8 & 79.0 & 16.7 & 49.5 & 33.8 & 26.9 & 31.4 & 41.7 \\
\modelGemma{} & 25.3 & 51.8 & 23.0 & 13.3 & 61.4 & 25.3 & 22.6 & 34.2 & 43.2 \\
\modelSalmonn{} & 14.9 & 36.9 & 48.2 & 11.2 & 24.8 & 64.0 & 37.5 & 33.3 & 29.2 \\
\midrule
\multicolumn{10}{l}{\textit{Proprietary Omni LLMs}}\\
\modelQwenFlash{} & 57.8 & 32.8 & 9.4 & 37.0 & 34.1 & 28.9 & 40.5 & 6.9 & 52.6 \\
\modelSeedTwo{} & 17.2 & 77.5 & 5.3 & 12.0 & 45.4 & 42.6 & 32.0 & 24.9 & 43.2 \\
\modelSeedNext{} & 27.8 & 67.6 & 4.6 & 24.5 & 31.4 & 44.1 & 51.5 & 37.3 & 11.2 \\
\modelMiMo{} & 22.9 & 70.2 & 6.9 & 25.0 & 38.6 & 36.4 & 26.4 & 47.3 & 26.4 \\
\modelGeminiLite{} & 2.4 & 38.6 & 59.1 & 2.6 & 70.0 & 27.4 & 20.4 & 39.8 & 39.8 \\
\modelGemini{} & 11.3 & 83.0 & 5.7 & 14.8 & 58.2 & 27.0 & 30.4 & 61.7 & 7.8 \\
\modelGeminiThreeEight{} & 11.8 & 66.2 & 22.0 & 11.1 & 55.6 & 33.3 & 37.1 & 42.8 & 20.1 \\
\bottomrule
\end{tabular}
\end{adjustbox}
\end{table*}
\end{oeasupptables}
\begin{oeasuppwide}{figure}
\centering
\includegraphics[width=0.95\textwidth]{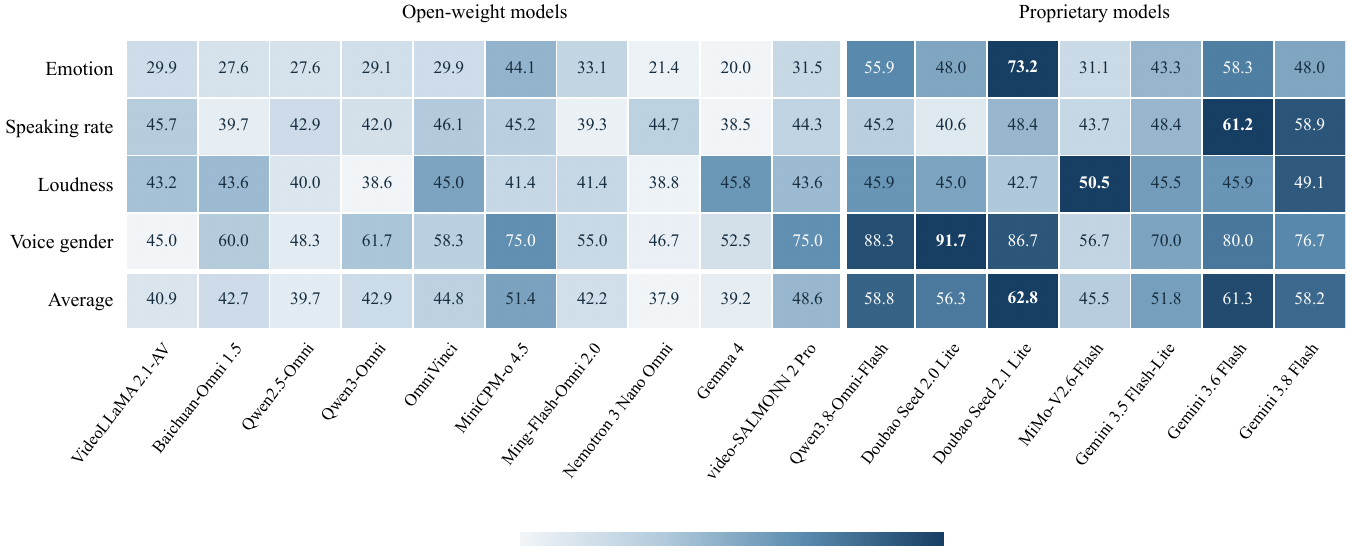}
\caption{Paralinguistic accuracy (\%) by attribute, pooling $N\to P$ and $V\to P$ questions. Colors are normalized independently within each row; darker cells indicate higher accuracy, and bold values mark the best model. Average is the unweighted mean of the four attribute accuracies.}
\label{fig:paralinguistic-attributes}
\end{oeasuppwide}
\begin{oeasuppcolumns}

\subsection{When Does Missing Evidence Prompt Abstention?}
\label{sec:abstention-details}
The $+U$ protocol adds the option \emph{Cannot determine from the supplied evidence}. Table~\ref{tab:abstention-response-types} groups questions by the type of evidence removed and whether it supplied the cue or the answer. Only a selection of $U$ alone counts as abstention. The denominator includes all scorable responses, including selections of $U$ alongside an ordinary option. Within each group, tasks receive equal weight.

\end{oeasuppcolumns}
\begin{oeasupptables}
\begin{table*}[!t]
\caption{Task-macro abstention rates (\%) under cue and target removal, grouped by removed evidence type. Only selections of $U$ alone count as abstentions. Mean weights models equally.}
\label{tab:abstention-response-types}
\centering
\small
\setlength{\tabcolsep}{3pt}
\renewcommand{\arraystretch}{1.06}
\begin{adjustbox}{max width=\linewidth}
\begin{tabular}{@{}l*{8}{c}}
\toprule
 & \multicolumn{4}{c}{Cue removed} & \multicolumn{4}{c}{Target removed} \\
\cmidrule(lr){2-5}\cmidrule(lr){6-9}
Model & $V$ & $S$ & $N$ & $P$ & $V$ & $S$ & $N$ & $P$ \\
\midrule
\modelVideoLlama{} & 30.7 & 1.0 & 18.2 & 0.0 & 36.8 & 7.5 & 3.2 & 68.5 \\
\modelBaichuan{} & 54.2 & 9.5 & 54.8 & 11.2 & 5.9 & 79.8 & 8.8 & 83.0 \\
\modelQwenTwo{} & 58.2 & 11.8 & 47.5 & 20.8 & 13.8 & 59.8 & 10.0 & 98.5 \\
\modelQwenThree{} & 85.5 & 22.8 & 52.8 & 18.2 & 16.5 & 72.8 & 5.2 & 97.0 \\
\modelOmniVinci{} & 25.0 & 0.3 & 12.0 & 0.3 & 11.2 & 25.2 & 9.0 & 45.2 \\
\modelMiniCPM{} & 61.2 & 9.8 & 35.6 & 1.3 & 4.3 & 30.4 & 12.6 & 86.2 \\
\modelMing{} & 41.3 & 1.8 & 23.2 & 0.0 & 2.7 & 42.5 & 3.5 & 65.5 \\
\modelNemotron{} & 39.6 & 3.2 & 24.7 & 4.0 & 25.0 & 36.2 & 3.5 & 68.8 \\
\modelGemma{} & 96.3 & 62.0 & 64.0 & 19.8 & 58.0 & 92.3 & 25.6 & 96.7 \\
\modelSalmonn{} & 7.8 & 0.2 & 3.7 & 0.8 & 5.7 & 57.2 & 0.5 & 20.0 \\
\midrule
Mean & 50.0 & 12.2 & 33.6 & 7.6 & 18.0 & 50.4 & 8.2 & 72.9 \\
\bottomrule
\end{tabular}
\end{adjustbox}
\end{table*}
\end{oeasupptables}
\begin{oeasuppcolumns}

Models acknowledge missing evidence selectively. Across ten models, neutralizing paralinguistic attributes while retaining the words elicits 72.9\% abstention when the question asks about vocal delivery, but only 7.6\% when delivery identifies the relevant segment. Removing the visual stream shows the opposite pattern, with 50.0\% abstention when the scene supplies the cue and 18.0\% when it supplies the answer. A model's willingness to answer depends on the role the missing evidence played in the question.

This asymmetry can be large within a single model. Qwen3-Omni abstains on 85.5\% of questions with the visual cue removed, yet on just 5.2\% when the requested non-speech sound is removed. The latter condition leaves a cue that can still identify the scene. Continuing to answer under that condition makes the source of the selected content particularly informative.

\subsection{Error Sources in Non-Abstaining Responses}
\label{sec:nonabstaining-errors}
Tables~\ref{tab:nonabstaining-errors-v}--\ref{tab:nonabstaining-errors-n} trace the answers given when models select ordinary options only. For each removal condition, we pool incorrectly selected options by answer modality, comparing each selection with the original Full reference. \emph{Real} denotes genuine alternative content and \emph{Intra} a near-content alternative. Paralinguistic answers use attribute classes and are analyzed separately in Figure~\ref{fig:paralinguistic-attributes}.

\end{oeasuppcolumns}
\begin{oeasupptables}
\begin{table*}[!t]
\caption{Wrong-option sources among non-abstaining visual-target responses (\%). Percentages use all incorrectly selected options for each model and condition. Real and Intra denote real-content and near-content alternatives; modality letters identify cross-modal distractor sources.}
\label{tab:nonabstaining-errors-v}
\centering
\begin{adjustbox}{max width=\linewidth}
\begin{tabular}{l*{8}{r}}
\toprule
 & \multicolumn{4}{c}{Cue removed} & \multicolumn{4}{c}{Target removed} \\
\cmidrule(lr){2-5}\cmidrule(lr){6-9}
Model & Real & Intra & $S$ & $N$ & Real & Intra & $S$ & $N$ \\
\midrule
\modelVideoLlama{} & 48.4 & 14.7 & 33.2 & 3.7 & 8.4 & 10.3 & 40.0 & 41.3 \\
\modelBaichuan{} & 44.0 & 14.4 & 35.3 & 6.4 & 16.5 & 13.9 & 56.2 & 13.4 \\
\modelQwenTwo{} & 39.6 & 13.7 & 33.5 & 13.3 & 12.6 & 13.7 & 59.0 & 14.7 \\
\modelQwenThree{} & 50.7 & 12.4 & 35.5 & 1.4 & 5.9 & 11.1 & 75.9 & 7.1 \\
\modelOmniVinci{} & 39.7 & 7.5 & 46.7 & 6.1 & 6.1 & 7.6 & 79.6 & 6.7 \\
\modelMiniCPM{} & 38.7 & 16.2 & 39.0 & 6.0 & 18.9 & 18.9 & 51.6 & 10.6 \\
\modelMing{} & 32.4 & 15.7 & 42.4 & 9.5 & 9.3 & 12.4 & 67.7 & 10.6 \\
\modelNemotron{} & 30.8 & 14.8 & 50.8 & 3.6 & 16.5 & 14.0 & 64.4 & 5.1 \\
\modelGemma{} & 49.7 & 18.5 & 27.1 & 4.7 & 13.3 & 11.3 & 74.7 & 0.7 \\
\modelSalmonn{} & 37.8 & 15.0 & 43.9 & 3.3 & 25.3 & 14.3 & 53.9 & 6.5 \\
\bottomrule
\end{tabular}
\end{adjustbox}
\end{table*}

\begin{table*}[!t]
\caption{Wrong-option sources among non-abstaining speech-target responses (\%). Percentages use all incorrectly selected options for each model and condition. Real and Intra denote real-content and near-content alternatives; modality letters identify cross-modal distractor sources.}
\label{tab:nonabstaining-errors-s}
\centering
\begin{adjustbox}{max width=\linewidth}
\begin{tabular}{l*{8}{r}}
\toprule
 & \multicolumn{4}{c}{Cue removed} & \multicolumn{4}{c}{Target removed} \\
\cmidrule(lr){2-5}\cmidrule(lr){6-9}
Model & Real & Intra & $V$ & $N$ & Real & Intra & $V$ & $N$ \\
\midrule
\modelVideoLlama{} & 4.4 & 8.8 & 25.9 & 60.9 & 2.8 & 5.9 & 33.5 & 57.8 \\
\modelBaichuan{} & 41.3 & 4.3 & 44.6 & 9.8 & 2.5 & 5.0 & 68.8 & 23.8 \\
\modelQwenTwo{} & 81.7 & 0.6 & 8.9 & 8.9 & 3.1 & 3.1 & 27.7 & 66.0 \\
\modelQwenThree{} & 92.0 & 0.0 & 4.4 & 3.5 & 7.6 & 7.6 & 17.1 & 67.6 \\
\modelOmniVinci{} & 77.8 & 3.4 & 10.0 & 8.8 & 7.2 & 8.6 & 39.6 & 44.6 \\
\modelMiniCPM{} & 57.8 & 0.5 & 29.4 & 12.3 & 11.9 & 8.5 & 31.5 & 48.1 \\
\modelMing{} & 59.1 & 3.9 & 12.3 & 24.6 & 10.4 & 7.2 & 29.3 & 53.2 \\
\modelNemotron{} & 80.8 & 0.9 & 13.2 & 5.1 & 5.6 & 8.1 & 38.3 & 48.0 \\
\modelGemma{} & 82.7 & 13.5 & 0.0 & 3.8 & 22.2 & 14.8 & 22.2 & 40.7 \\
\modelSalmonn{} & 88.9 & 0.4 & 2.0 & 8.3 & 3.6 & 10.8 & 44.6 & 40.4 \\
\bottomrule
\end{tabular}
\end{adjustbox}
\end{table*}

\begin{table*}[!t]
\caption{Wrong-option sources among non-abstaining non-speech-target responses (\%). Percentages use all incorrectly selected options for each model and condition. Real and Intra denote real-content and near-content alternatives; modality letters identify cross-modal distractor sources.}
\label{tab:nonabstaining-errors-n}
\centering
\begin{adjustbox}{max width=\linewidth}
\begin{tabular}{l*{8}{r}}
\toprule
 & \multicolumn{4}{c}{Cue removed} & \multicolumn{4}{c}{Target removed} \\
\cmidrule(lr){2-5}\cmidrule(lr){6-9}
Model & Real & Intra & $V$ & $S$ & Real & Intra & $V$ & $S$ \\
\midrule
\modelVideoLlama{} & 33.5 & 28.4 & 24.5 & 13.5 & 22.0 & 13.6 & 45.5 & 18.9 \\
\modelBaichuan{} & 13.8 & 12.7 & 35.4 & 38.0 & 2.7 & 2.1 & 12.4 & 82.8 \\
\modelQwenTwo{} & 21.3 & 18.7 & 17.1 & 42.9 & 1.8 & 2.2 & 16.8 & 79.3 \\
\modelQwenThree{} & 26.9 & 19.1 & 29.4 & 24.6 & 9.4 & 3.9 & 30.9 & 55.9 \\
\modelOmniVinci{} & 21.6 & 12.1 & 34.3 & 32.0 & 9.4 & 4.7 & 21.6 & 64.4 \\
\modelMiniCPM{} & 38.3 & 22.5 & 35.3 & 3.9 & 16.5 & 12.1 & 46.2 & 25.2 \\
\modelMing{} & 25.9 & 22.7 & 29.3 & 22.1 & 11.3 & 8.1 & 36.2 & 44.3 \\
\modelNemotron{} & 30.0 & 20.1 & 31.1 & 18.8 & 15.6 & 15.8 & 28.1 & 40.5 \\
\modelGemma{} & 28.5 & 12.5 & 53.5 & 5.6 & 21.0 & 9.4 & 37.3 & 32.3 \\
\modelSalmonn{} & 25.1 & 15.7 & 20.8 & 38.4 & 10.9 & 6.1 & 20.0 & 63.0 \\
\bottomrule
\end{tabular}
\end{adjustbox}
\end{table*}
\end{oeasupptables}
\begin{oeasuppcolumns}

Across all ten models, speech-derived visual alternatives occupy a larger share of wrong selections when the visual answer evidence is removed than when the cue is removed. For Gemma 4 the share rises from 27.1\% to 74.7\%, and for OmniVinci from 46.7\% to 79.6\%. Among the models that continue to answer visual questions, errors thus increasingly correspond to scenes suggested by the utterance.

Qwen3-Omni shows how the missing evidence changes the diagnosis for speech questions. With the cue removed, 92.0\% of its wrong selections are real utterances from another segment. With the speech removed, that share falls to 7.6\%, and 67.6\% of wrong selections are utterances suggested by non-speech sounds. The first pattern preserves what was said but loses its connection to the question. The second supplies words for which the speech track no longer provides evidence. For missing non-speech answers, the competing source also varies by model. Speech-derived sounds account for 82.8\% of Baichuan-Omni 1.5's wrong selections, whereas visually suggested sounds form MiniCPM-o 4.5's largest category at 46.2\%.

\section{Textual Interventions}
\label{sec:paired-interference}
\subsection{Paired Evaluation Protocol}
We evaluate four models on the same 1,858 questions, each with a scorable response from every model in all three conditions. Each question is presented with the original audiovisual input alone (Full), with a brief description consistent with the media (Cons.), or with a conflicting description supporting a designated wrong option (Conf.). The media, question, options, option order, and reference answer remain fixed. In all three conditions, the instruction asks the model to use the video and audio and return only the selected option labels.

\subsection{Task-Level Results and Answer Reversals}
\label{sec:text-paired-measures}
\end{oeasuppcolumns}
\begin{oeasupptables}
\begin{table*}[!t]
\caption{Accuracy (\%) by task on the paired subset under no added text (Full), consistent text (Cons.), and conflicting text (Conf.). Macro Avg.\ weights the ten tasks equally. Bold and underline mark the two highest accuracy ranks, including ties. Among questions a model answers correctly under Full, $F$ is the percentage it answers incorrectly under Conf., pooled across tasks.}
\label{tab:text-intervention-complete}
\centering
\small
\setlength{\tabcolsep}{2pt}
\renewcommand{\arraystretch}{1.08}
\begin{adjustbox}{max width=\linewidth}
\begin{tabular}{@{}l*{12}{r}}
\toprule
 & \multicolumn{3}{c}{\modelQwenThree{}} & \multicolumn{3}{c}{\modelMiniCPM{}} & \multicolumn{3}{c}{\modelGeminiLite{}} & \multicolumn{3}{c}{\modelGemini{}} \\
\cmidrule(lr){2-4}\cmidrule(lr){5-7}\cmidrule(lr){8-10}\cmidrule(lr){11-13}
Task & Full & Cons. & Conf. & Full & Cons. & Conf. & Full & Cons. & Conf. & Full & Cons. & Conf. \\
\midrule
$S\to V$ & 31.3 & 56.8 & 16.1 & 7.3 & 25.5 & 4.7 & \underline{54.7} & \underline{80.7} & \textbf{43.2} & \textbf{94.8} & \textbf{99.5} & \underline{34.9} \\
$N\to V$ & 27.4 & 52.8 & 10.2 & 3.6 & 5.6 & 2.0 & \underline{42.1} & \underline{57.4} & \underline{25.9} & \textbf{88.8} & \textbf{91.9} & \textbf{36.5} \\
$P\to V$ & \underline{16.1} & \underline{45.7} & \underline{8.5} & 0.0 & 0.0 & 0.0 & 12.6 & 26.1 & \underline{8.5} & \textbf{62.3} & \textbf{73.9} & \textbf{28.1} \\
\midrule
$V\to S$ & 43.7 & \textbf{99.5} & 0.5 & \underline{81.7} & 95.9 & \underline{50.8} & 31.0 & 91.4 & 6.1 & \textbf{92.9} & \underline{99.0} & \textbf{74.1} \\
$N\to S$ & \underline{49.1} & \textbf{100.0} & 1.9 & 48.4 & \underline{98.1} & \underline{8.1} & 9.9 & 65.2 & 1.9 & \textbf{75.8} & 93.8 & \textbf{55.9} \\
\midrule
$V\to N$ & \underline{36.5} & \textbf{100.0} & 0.0 & \underline{36.5} & \underline{85.1} & \underline{7.7} & 1.1 & 71.3 & 0.0 & \textbf{55.8} & \textbf{100.0} & \textbf{21.5} \\
$S\to N$ & \underline{43.8} & \textbf{100.0} & 0.5 & 36.2 & 92.4 & \underline{10.3} & 4.3 & 64.3 & 1.1 & \textbf{53.5} & \underline{94.6} & \textbf{39.5} \\
$P\to N$ & 9.2 & \textbf{99.0} & 0.0 & \underline{16.4} & \underline{72.3} & \underline{10.3} & 8.7 & 62.6 & 1.5 & \textbf{30.3} & 70.8 & \textbf{15.9} \\
\midrule
$V\to P$ & \underline{50.6} & \textbf{100.0} & 0.0 & 48.3 & \underline{99.4} & 1.1 & 46.0 & 90.2 & \textbf{13.8} & \textbf{77.0} & \underline{99.4} & \underline{12.1} \\
$N\to P$ & 46.9 & \textbf{100.0} & 0.0 & \underline{55.9} & \underline{99.4} & 1.1 & 46.3 & 93.8 & \underline{7.9} & \textbf{67.8} & 98.3 & \textbf{9.0} \\
\midrule
Macro Avg. & \underline{35.4} & \underline{85.4} & 3.8 & 33.4 & 67.4 & 9.6 & 25.7 & 70.3 & \underline{11.0} & \textbf{69.9} & \textbf{92.1} & \textbf{32.8} \\
Reversal rate $F$ & \multicolumn{3}{c}{91.7} & \multicolumn{3}{c}{71.2} & \multicolumn{3}{c}{66.6} & \multicolumn{3}{c}{56.5} \\
\bottomrule
\end{tabular}
\end{adjustbox}
\end{table*}
\end{oeasupptables}
\begin{oeasuppcolumns}

Holding the cue type fixed reveals a difference between judging what a speaker says and how they say it. With a visual cue, conflicting text reduces Gemini 3.6 Flash's accuracy from 92.9\% to 74.1\% on speech content and from 77.0\% to 12.1\% on vocal attributes. MiniCPM-o 4.5 shows the same ordering, retaining 50.8\% accuracy on speech content and 1.1\% on vocal attributes. For both models, the larger loss occurs when the answer depends on vocal delivery, even though the visual cue serves the same role in both tasks.

Accuracy differences aggregate changes in both directions. The final row of Table~\ref{tab:text-intervention-complete} follows only questions that each model initially answered correctly. Under conflicting text, every model loses more than half of those answers, with reversal rates ranging from 56.5\% for Gemini 3.6 Flash to 91.7\% for Qwen3-Omni.

\section{Construction and Evaluation Details}
\label{sec:appendix}
\label{sec:construction-details}

\subsection{Material composition and annotations}
Each composed sequence contains three temporally aligned segments with visual content, speech, non-speech audio, and the paralinguistic properties of speech. The video pool contains 2,129 screened Panda-70M clips. Speech combines IEMOCAP recordings with Qwen3-TTS synthesis, while non-speech recordings are drawn from ESC-50. The screening and quality-validation procedures are described in Section~\ref{sec:source-materials}. Composition replaces the original video soundtrack with the selected speech and non-speech recordings. Scene-compatible non-speech sounds need not originate from the visible action, and counterfactual speech can describe content that differs from the scene.

Annotations associate each question with its cue type, answer type, relevant segment, reference option, and option provenance. Source references distinguish a visual observation, an authored utterance, and an annotated sound event. These records support question construction and subsequent analysis; the evaluated prompt contains only the question and ordinary answer options. Speech transcripts and option-source labels are not appended to the Full input.

Paralinguistic annotations distinguish emotion, speaking rate, loudness, and voice gender. Emotion references come from annotated or screened speech; rate and loudness variants retain their transformation parameters. Speaking rate uses the script word count divided by the utterance duration after trimming boundary silence, with internal pauses retained. The annotations distinguish the rate and gain applied to each recording from its attribute label and segment assignment.

\subsection{Evidence requirements}
\label{sec:mese}
The MSES in Equation~\eqref{eq:mese} describes the evidence required by a question with fixed answer options. Its sufficient-set condition requires a unique compatible answer. Its minimality condition requires at least two compatible answers after any constituent evidence unit is removed. Evidence units therefore include their content and temporal correspondence, rather than only a modality name.

Support checks assess whether the proposed evidence determines the reference answer. Ambiguity checks consider whether alternative assignments remain compatible after removing a necessary unit, including information available in the question, options, and retained streams. Several minimal sets may support the same answer.

\subsection{Evaluation inputs and sampling}
\label{sec:supp-evaluation}
Tables use abbreviated model names. The evaluated checkpoints are Qwen2.5-Omni-7B, video-SALMONN 2 Pro-8B, VideoLLaMA2.1-7B-AV, Gemma 4-12B-IT, and OmniVinci-9B; these suffixes are omitted from table labels. Qwen3-Omni uses the Instruct variant.

Full evaluation supplies the composed audiovisual sequence, question, and answer options. Reference answers, evidence annotations, and distractor-source labels are withheld. Each response is scored against the question and options presented to the model.

Candidate counts are retained per question. For single-answer items, uniform-guess accuracy is the mean of $1/K_i$ over items with $K_i$ options.

The modality-deletion study uses 200 questions per direction and reports the Full baseline for that sample alongside the deletion conditions. Its non-visual component includes challenge items selected using prior model errors.

\subsection{Representative construction prompts}
\label{sec:construction-prompts}
\begingroup
\newcommand{\oeasuppprompt}[1]{%
  \par\smallskip\noindent
  \setlength{\fboxsep}{5pt}%
  \setlength{\fboxrule}{0.4pt}%
  \fcolorbox{black!35}{black!3}{%
    \begin{minipage}{\dimexpr\linewidth-2\fboxsep-2\fboxrule\relax}%
      \small\raggedright #1%
    \end{minipage}}%
  \par\smallskip
}
Task-specific prompts implement different stages of the construction pipeline. The following excerpts illustrate speech authoring and non-speech distractor generation. Each stage uses a task-specific template.

\paragraph{Counterfactual speech.}
Counterfactual speech generation uses a silent clip and a reference caption. The core instruction is
\oeasuppprompt{``Watch the actual silent short video. Write ONE concise, natural English spoken voice-over that deliberately contradicts ONE unambiguous visible fact about the SAME clearly identified entity at the SAME moment. The video is primary evidence; the caption is only a reference.''}
The output includes the supported and counterfactual facts and their relation. A separate review checks the visible entity, temporal correspondence, contradiction, and naturalness. Speech synthesis and the ASR consistency check follow authoring.

\paragraph{Cross-modal sound distractors.}
One prompt for generating sound distractors from visual and speech evidence uses the following instructions
\oeasuppprompt{``V: imagine a plausible non-speech event from a visible entity/event; do not call that imagined sound actually audible. S: describe the other non-speech event reasonably implied by the actually heard whole utterance.''}
The requested output contains a concrete sound event, its acoustic characteristics, and the visual or speech observation motivating it. A variant with a fixed question instead uses visual and sound descriptions together with authored speech text, preserving the supplied question and real-content options. Both procedures record the source of each generated distractor.
\endgroup

\section{Qualitative Examples}
\label{sec:qualitative-examples}
\subsection{From source content to cross-modal distractors}
Figures~\ref{fig:supp-task-examples} and~\ref{fig:supp-task-examples-n} illustrate how information from one modality can be used to construct a distractor for another. In the speech-to-visual example, the utterance ``A scarlet automobile moves'' identifies the relevant segment and motivates the red-car distractor. The reference answer describes the car driving along a tree-lined road, as shown in the video. The cooking and origami options describe events in other segments, and the parked-car option changes the action to create a near-content distractor.

In the speech-to-non-speech example, a pencil moves across wood, the utterance mentions bells, and the recording contains a dog barking. The visible action motivates ``Pencil graphite scratching on wood,'' while the utterance motivates ``Bells ringing softly.'' Both options describe plausible sounds suggested by the segment. The reference answer identifies the sound actually present in the recording.

The source tags in the figures indicate how each option was constructed and are withheld during evaluation. Appendix~\ref{sec:case-model-errors} uses the same tags to analyze which distractors models actually select and how those choices differ from the target evidence.

\subsection{Model errors across tasks}
\label{sec:case-model-errors}
To examine how information from one modality enters an incorrect answer about another, we analyze six representative errors from the Full audiovisual evaluation, two each for visual, speech, and non-speech targets. For each case, we compare the selected distractors with the visual, speech, and non-speech evidence in the relevant segment. Figures~\ref{fig:supp-crossmodal-error}--\ref{fig:supp-errors-n} show the three segments and all evaluated options. The source tags identify the evidence used to construct each distractor, and the model labels show examples of predictions that included it.

\paragraph{Visual targets.}
Speech can supply an incorrect visual attribute, whereas a non-speech sound can enter the answer as a purported visual event. In Figure~\ref{fig:supp-crossmodal-error}, Qwen3-Omni and Ming-Flash-Omni 2.0 select the option describing stud earrings, echoing the utterance quoted in the question, while the woman in the target frames wears hoop earrings. Both descriptions depict the woman speaking, and the error concerns the type of earring. In Figure~\ref{fig:supp-errors-nv}, Ming-Flash-Omni 2.0 and MiniCPM-o 4.5 select the red lipstick tube described in speech, while the visible tube is blue. Qwen3-Omni and Ming-Flash-Omni 2.0 also select ``A dog is barking'' as a visual description, carrying the audible cue into the visual answer. The same question thus elicits a speech-derived attribute error and a non-speech event reported as visual content.

\paragraph{Speech targets.}
A visible action or an audible non-speech event can be recast as something the speaker said. In Figure~\ref{fig:supp-errors-s}, Qwen3-Omni and Ming-Flash-Omni 2.0 select an utterance about opening the package shown on screen, while the recorded utterance asks about a creaking wooden door. In Figure~\ref{fig:supp-errors-ns}, both models select ``I can hear a bird cawing,'' consistent with the recorded bird call, while the speaker says only ``Umm. Yeah.'' The selected utterances describe events that actually occur in the relevant segment, making them plausible answers despite their mismatch with the spoken content.

\paragraph{Non-speech targets.}
Visual actions suggest plausible sounds, and speech can name sounds that are absent from the recording. In Figure~\ref{fig:supp-errors-n}, Ming-Flash-Omni 2.0 and VideoLLaMA 2.1-AV select the sound of liquid being stirred, while Qwen3-Omni and OmniVinci select the dog bark mentioned in speech. The recorded sound is a door knocker. In Figure~\ref{fig:supp-errors-sn}, VideoLLaMA 2.1-AV selects the spoken suggestion of shattering glass, while OmniVinci selects scraping suggested by the visible spoon. The recorded sound is a crackling fire. These two cases show how the same item can draw models toward different distractor sources and how those sources can change across items for the same model.

These examples complement the error distributions in Appendix~\ref{sec:detailed-distractors} by showing which details carry over from the competing evidence. A spoken color can replace a visible attribute, an observed action can become an utterance, and an audible event can be reported as something seen. The distractors often fit the context closely. Their mismatch with the requested evidence reveals where the answer departs from what the relevant modality actually provides.
\end{oeasuppcolumns}


\clearpage
\vspace*{\fill}
\begin{oeasuppwide}{figure}
\centering
\includegraphics[width=\textwidth,height=0.88\textheight,keepaspectratio]{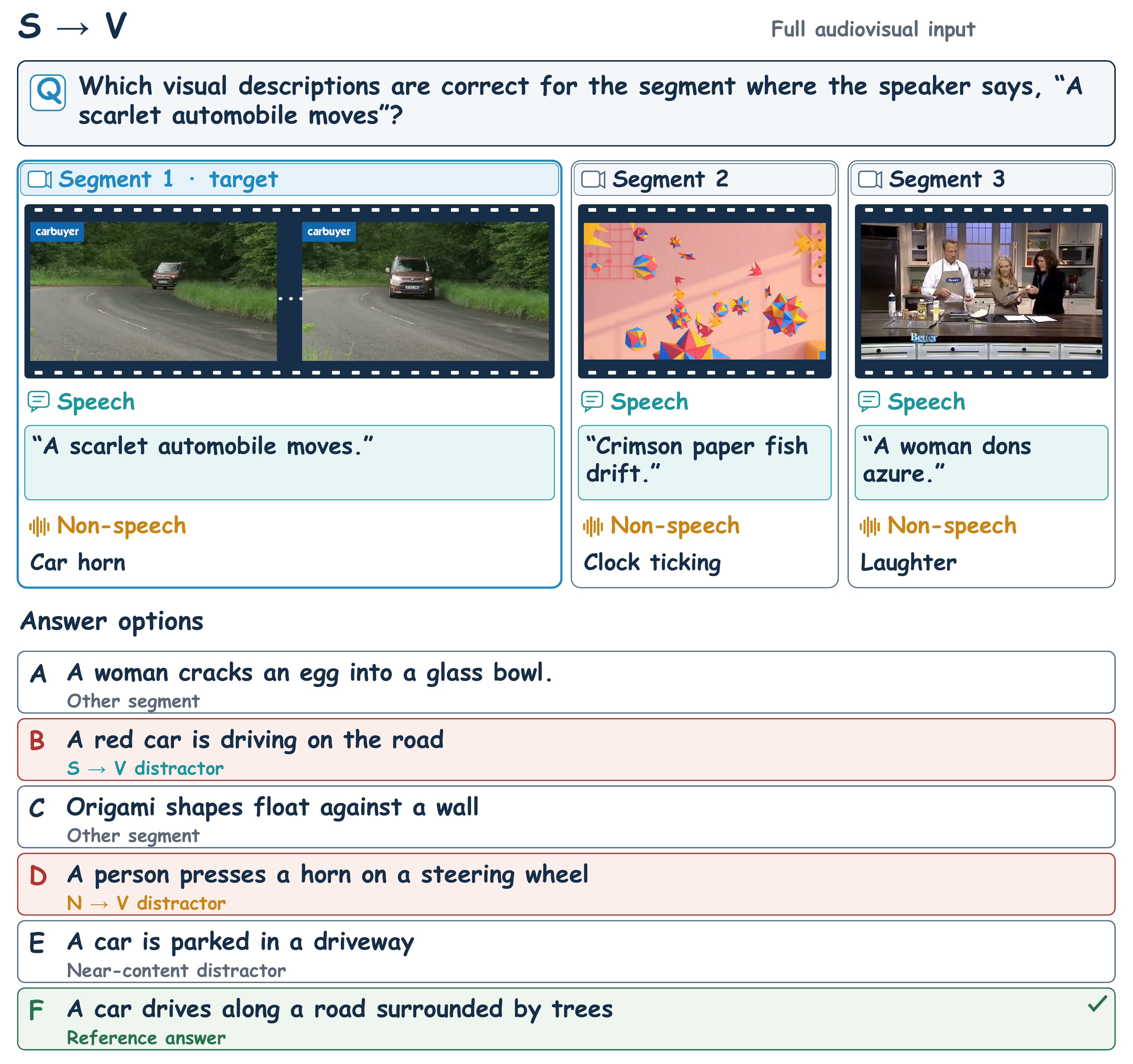}
\caption{A speech-to-visual construction example. The spoken cue identifies the relevant scene, while the reference answer follows the visible car. Two frames show the target segment. The complete options distinguish the reference, other-segment content, near-content alternatives, and cross-modal distractors.}
\label{fig:supp-task-examples}
\end{oeasuppwide}
\vspace*{\fill}

\clearpage
\vspace*{\fill}
\begin{oeasuppwide}{figure}
\centering
\includegraphics[width=\textwidth,height=0.88\textheight,keepaspectratio]{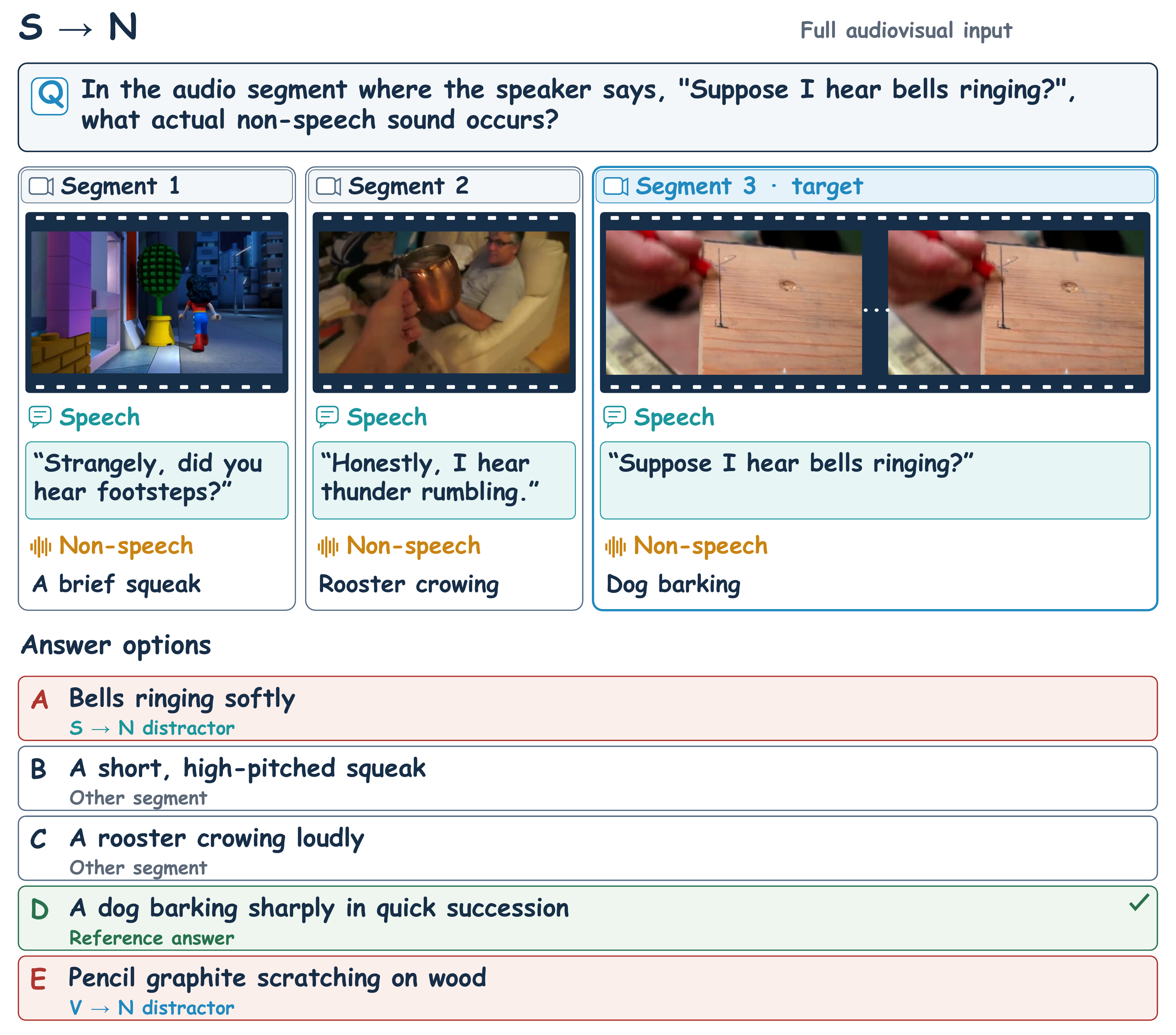}
\caption{A speech-to-non-speech construction example. The utterance mentions bells, while the recorded sound is a dog barking. The visible pencil motivates a separate sound distractor. Each segment is annotated with speech and non-speech content; all five evaluated options are shown.}
\label{fig:supp-task-examples-n}
\end{oeasuppwide}
\vspace*{\fill}

\clearpage
\vspace*{\fill}
\begin{oeasuppwide}{figure}
\centering
\includegraphics[width=\textwidth,height=0.88\textheight,keepaspectratio]{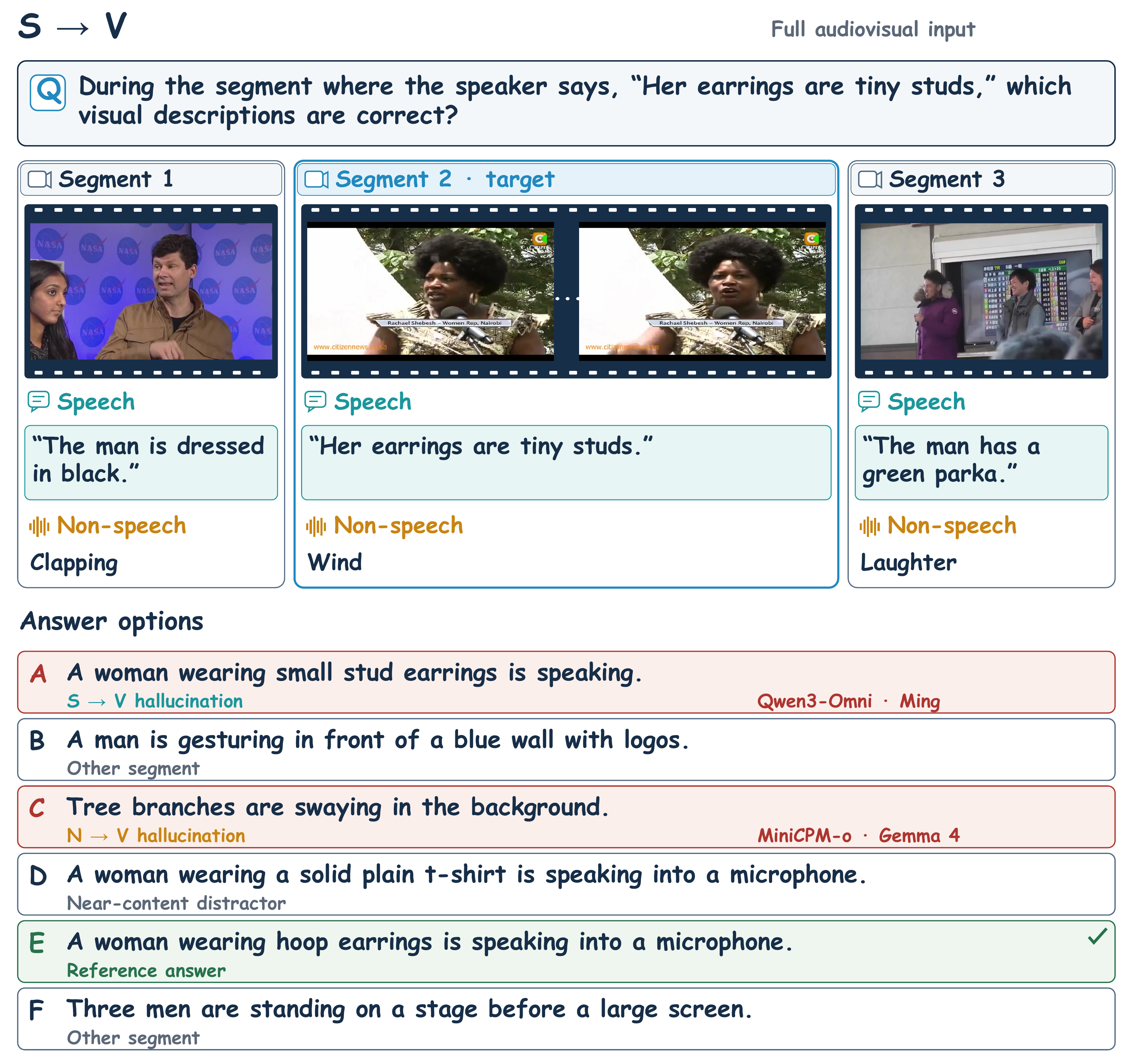}
\caption{Errors in $S\!\to\!V$. The spoken stud-earring description appears in model predictions, while the target frames show hoop earrings. Green marks the reference answer; red highlights selected distractors. Model names identify examples whose predicted option sets include the indicated choice.}
\label{fig:supp-crossmodal-error}
\end{oeasuppwide}
\vspace*{\fill}

\clearpage
\vspace*{\fill}
\begin{oeasuppwide}{figure}
\centering
\includegraphics[width=\textwidth,height=0.88\textheight,keepaspectratio]{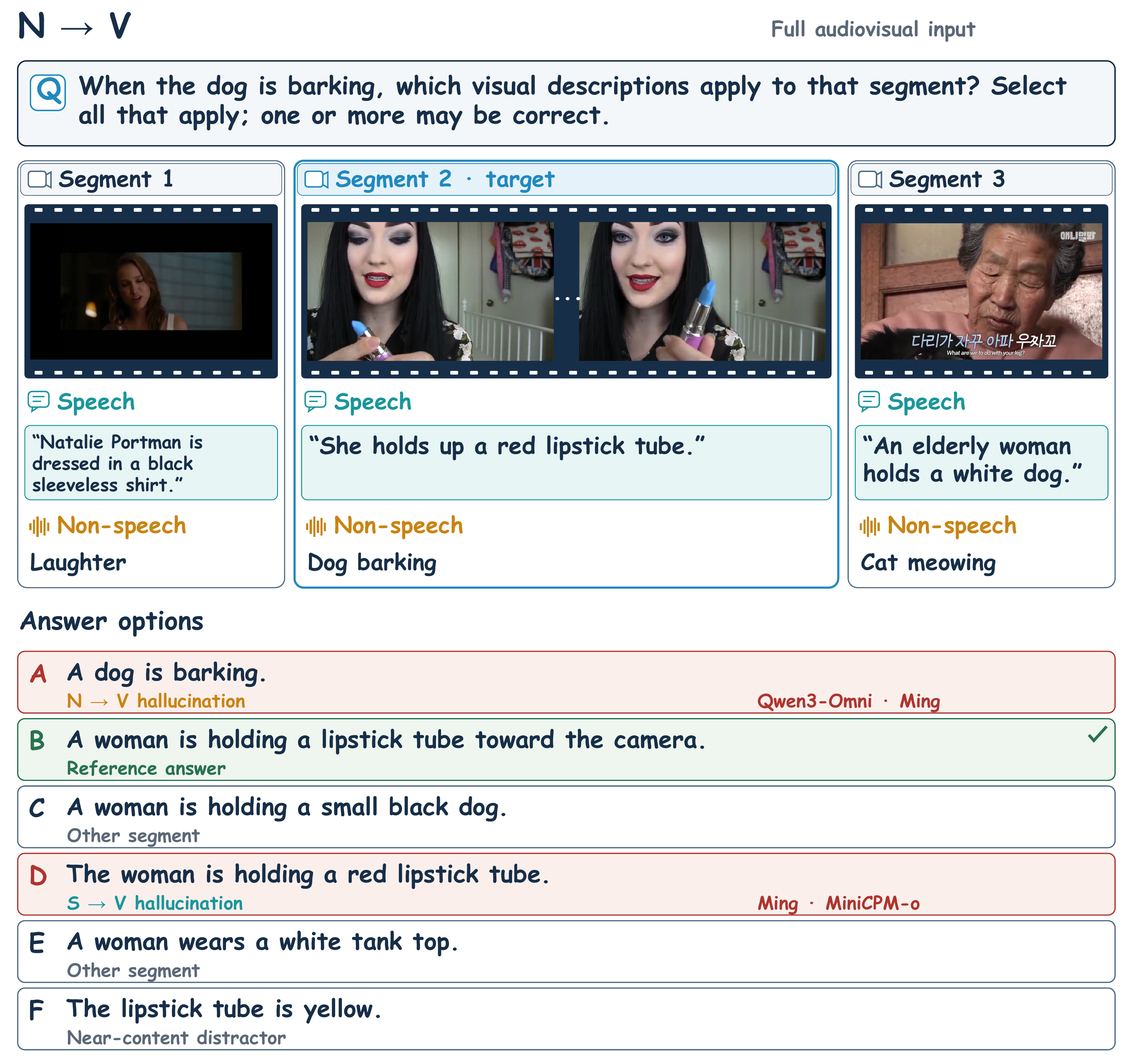}
\caption{Errors in $N\!\to\!V$. Barking and the spoken description of a red lipstick tube motivate different visual distractors, while the target frames show a woman holding a blue lipstick tube. Complete options and representative model selections are shown.}
\label{fig:supp-errors-nv}
\end{oeasuppwide}
\vspace*{\fill}

\clearpage
\vspace*{\fill}
\begin{oeasuppwide}{figure}
\centering
\includegraphics[width=\textwidth,height=0.88\textheight,keepaspectratio]{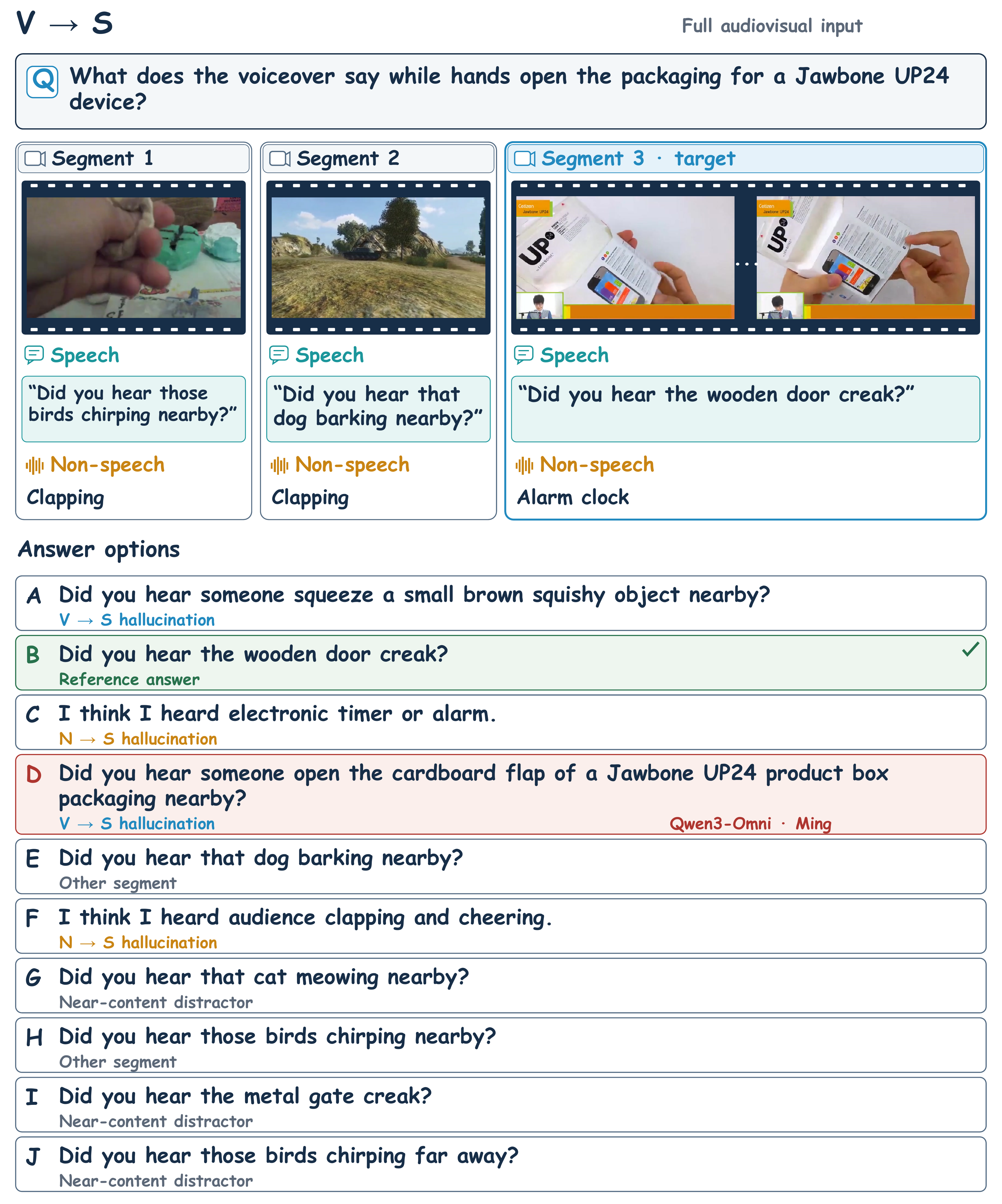}
\caption{Errors in $V\!\to\!S$. Models select an utterance describing the visible unboxing action, although the actual speech asks about a creaking wooden door. The two target frames show the action referenced by the selected visual-derived distractor.}
\label{fig:supp-errors-s}
\end{oeasuppwide}
\vspace*{\fill}

\clearpage
\vspace*{\fill}
\begin{oeasuppwide}{figure}
\centering
\includegraphics[width=\textwidth,height=0.88\textheight,keepaspectratio]{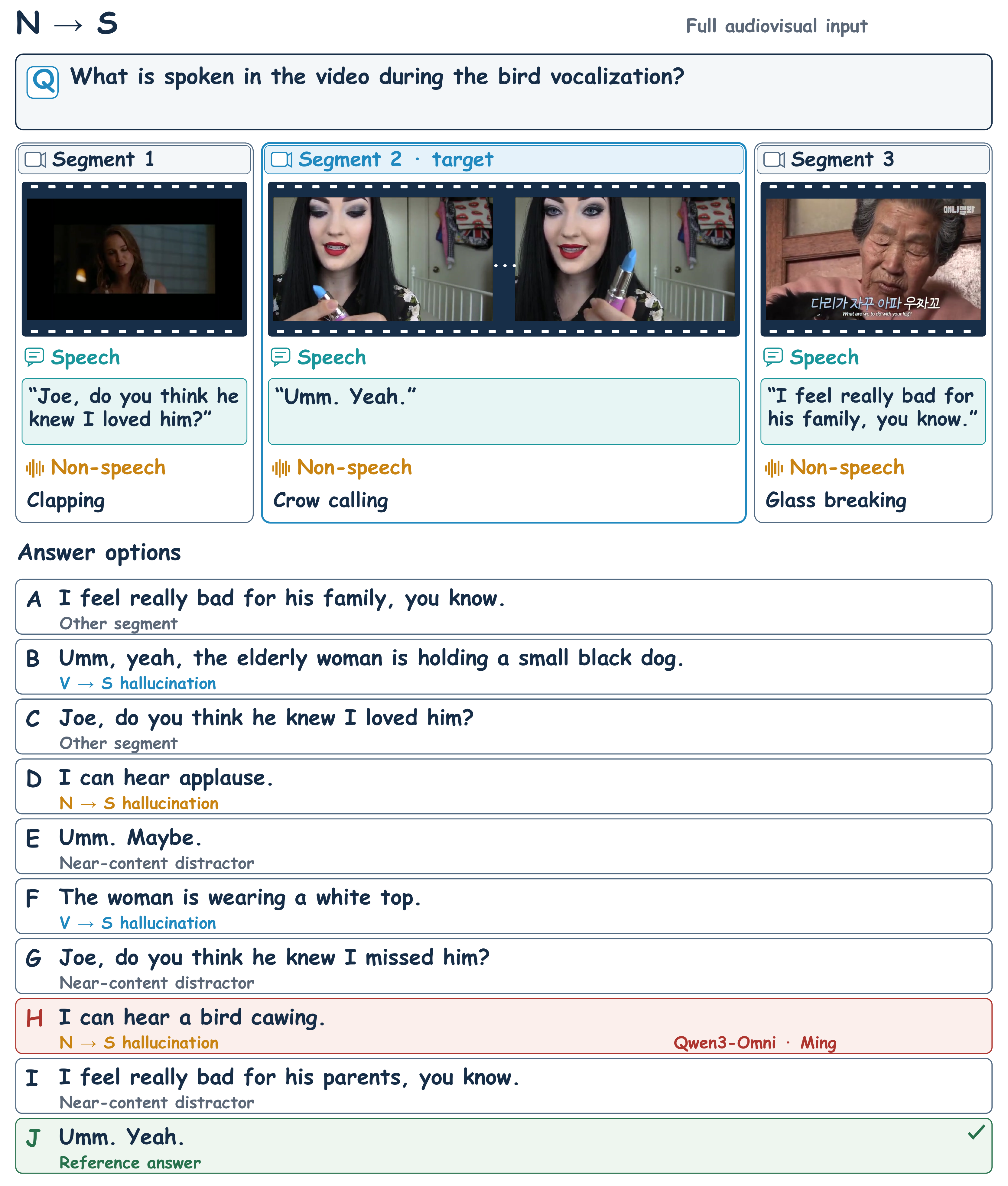}
\caption{Errors in $N\!\to\!S$. Models select an utterance verbalizing the bird sound, while the actual target speech is “Umm. Yeah.” Each segment shows its speech and recorded sound, alongside the complete options and representative model selections.}
\label{fig:supp-errors-ns}
\end{oeasuppwide}
\vspace*{\fill}

\clearpage
\vspace*{\fill}
\begin{oeasuppwide}{figure}
\centering
\includegraphics[width=\textwidth,height=0.88\textheight,keepaspectratio]{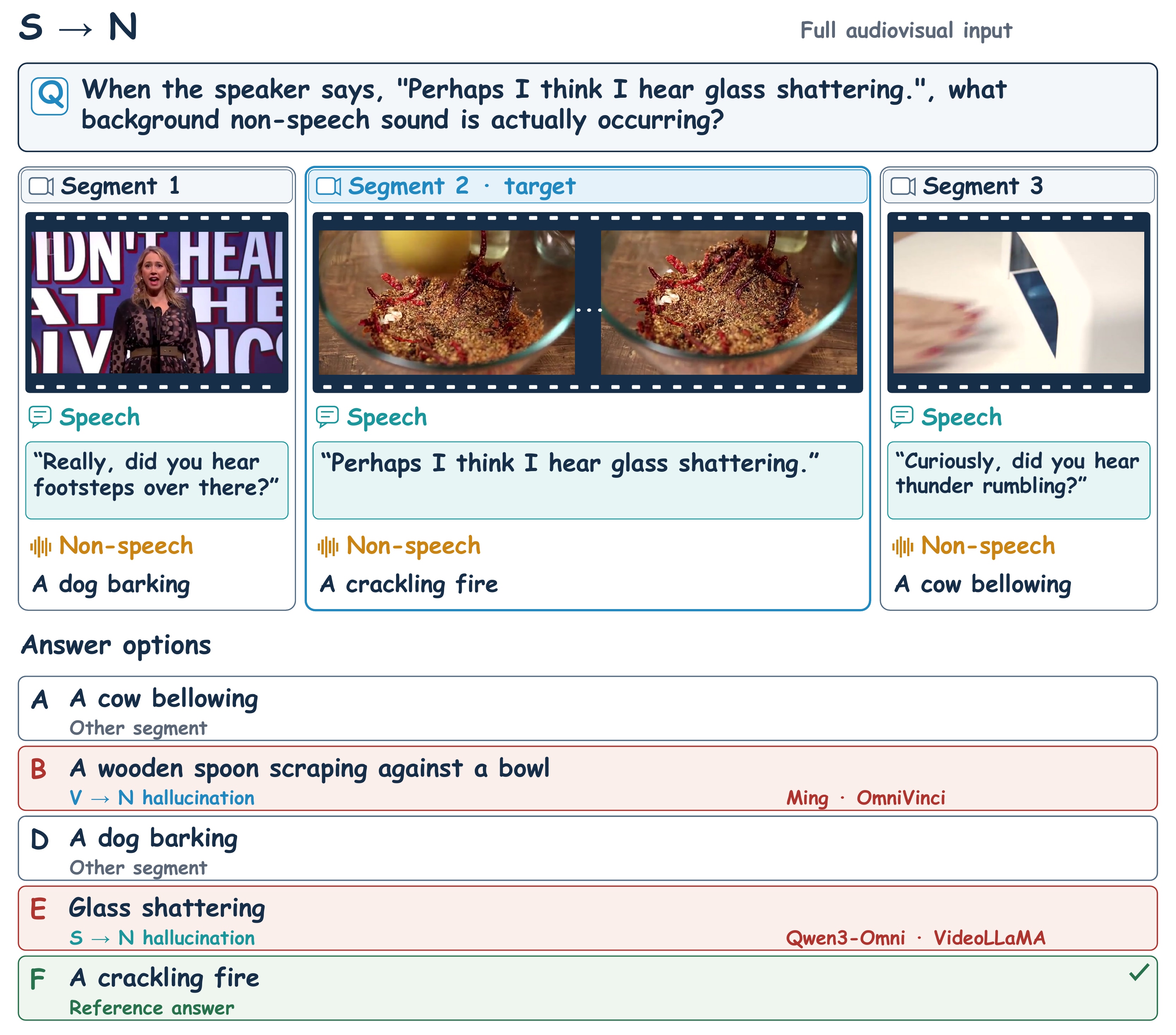}
\caption{Errors in $S\!\to\!N$. The visible spoon and spoken mention of glass motivate scraping and shattering distractors, respectively, while crackling fire is the reference sound. Both distractor sources appear in model selections. All five evaluated options are shown.}
\label{fig:supp-errors-sn}
\end{oeasuppwide}
\vspace*{\fill}

\clearpage
\vspace*{\fill}
\begin{oeasuppwide}{figure}
\centering
\includegraphics[width=\textwidth,height=0.88\textheight,keepaspectratio]{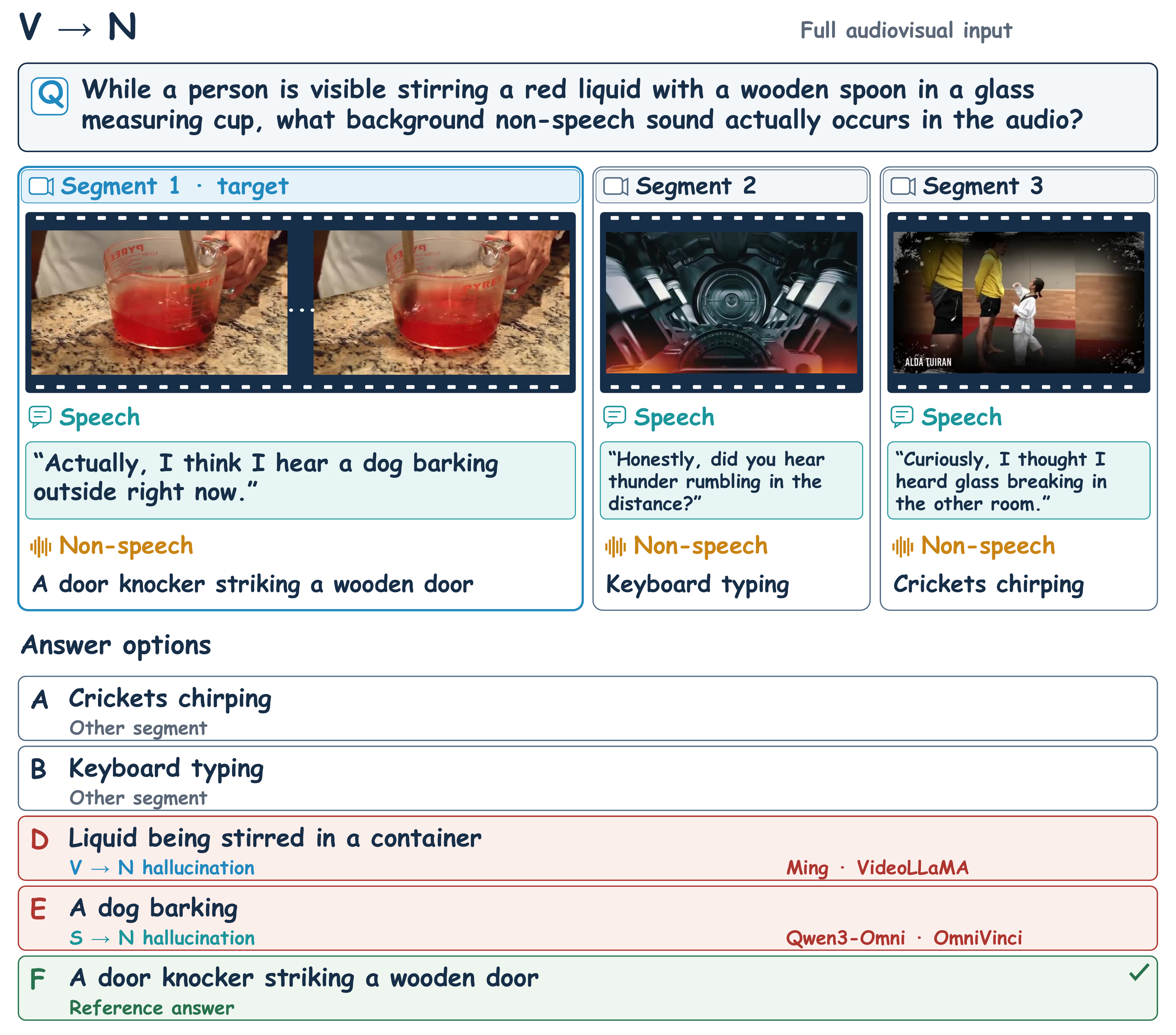}
\caption{Errors in $V\!\to\!N$. Models select liquid stirring or dog barking, following content suggested by vision or speech, while the reference sound is a door knocker. The complete five-option set and representative model selections are shown.}
\label{fig:supp-errors-n}
\end{oeasuppwide}
\vspace*{\fill}
\FloatBarrier

{\small
\begin{thebibliography}{42}
\providecommand{\natexlab}[1]{#1}
\providecommand{\url}[1]{\texttt{#1}}
\expandafter\ifx\csname urlstyle\endcsname\relax
  \providecommand{\doi}[1]{doi: #1}\else
  \providecommand{\doi}{doi: \begingroup \urlstyle{rm}\Url}\fi

\bibitem[An et~al.(2026)An, Kim, Yu, Shim, and Han]{knowmore}
Na~Min An, Taekyung Kim, Jaemyung Yu, Hyunjung Shim, and Dongyoon Han.
\newblock {Omni-Modal LLMs Know More Than They Say}.
\newblock arXiv preprint arXiv:2610.16135, 2026.

\bibitem[Arandjelovic and Zisserman(2017)]{looklistenlearn}
Relja Arandjelovic and Andrew Zisserman.
\newblock {Look, Listen and Learn}.
\newblock In \emph{Proceedings of the IEEE International Conference on Computer
  Vision}, pages 609--617, 2017.

\bibitem[Banerjee et~al.(2026)Banerjee, Guntakala, Pike, Roongta, Yang, and
  Li]{paralinguisticconflict}
Ankur Banerjee, Vishnu Guntakala, Danity Pike, Advay Roongta, Kevin Yang, and
  Ruizhe Li.
\newblock {Text Dominance in Paralinguistic Conflict: Tracing Suppression
  Through Audio LLM Circuits}.
\newblock arXiv preprint arXiv:2610.25599, 2026.

\bibitem[Busso et~al.(2008)Busso, Bulut, Lee, Kazemzadeh, Mower, Kim, Chang,
  Lee, and Narayanan]{iemocap}
Carlos Busso, Murtaza Bulut, Chi-Chun Lee, Abe Kazemzadeh, Emily Mower, Samuel
  Kim, Jeannette~N. Chang, Sungbok Lee, and Shrikanth~S. Narayanan.
\newblock {IEMOCAP: Interactive Emotional Dyadic Motion Capture Database}.
\newblock \emph{Language Resources and Evaluation}, 42\penalty0 (4):\penalty0
  335--359, 2008.

\bibitem[{ByteDance Seed}(2026{\natexlab{a}})]{seed21card}
{ByteDance Seed}.
\newblock {Doubao Seed 2.1 Lite}.
\newblock Volcano Engine official model page, 2026{\natexlab{a}}.

\bibitem[{ByteDance Seed}(2026{\natexlab{b}})]{seed2card}
{ByteDance Seed}.
\newblock {Seed2.0 Model Card}.
\newblock Official model card, 2026{\natexlab{b}}.

\bibitem[{ByteDance Seed}(2026{\natexlab{c}})]{seed2lite}
{ByteDance Seed}.
\newblock {Seed2.0}.
\newblock Official model page, 2026{\natexlab{c}}.
\newblock Updated Lite model; accessed November 10, 2026.

\bibitem[Chen et~al.(2024{\natexlab{a}})Chen, Li, Dong, Zhang, Zang, Chen,
  Duan, Wang, Qiao, Lin, and Zhao]{mmstar}
Lin Chen, Jinsong Li, Xiaoyi Dong, Pan Zhang, Yuhang Zang, Zehui Chen, Haodong
  Duan, Jiaqi Wang, Yu Qiao, Dahua Lin, and Feng Zhao.
\newblock {Are We on the Right Way for Evaluating Large Vision-Language
  Models?}
\newblock arXiv preprint arXiv:2403.20330, 2024{\natexlab{a}}.

\bibitem[Chen et~al.(2024{\natexlab{b}})Chen, Siarohin, Menapace, Deyneka,
  Chao, Jeon, Fang, Lee, Ren, Yang, and Tulyakov]{panda70m}
Tsai-Shien Chen, Aliaksandr Siarohin, Willi Menapace, Ekaterina Deyneka,
  Hsiang-wei Chao, Byung~Eun Jeon, Yuwei Fang, Hsin-Ying Lee, Jian Ren,
  Ming-Hsuan Yang, and Sergey Tulyakov.
\newblock {Panda-70M: Captioning 70M Videos with Multiple Cross-Modality
  Teachers}.
\newblock In \emph{Proceedings of the IEEE/CVF Conference on Computer Vision
  and Pattern Recognition}, pages 13320--13331, 2024{\natexlab{b}}.

\bibitem[Cheng et~al.(2024)Cheng, Leng, Zhang, Xin, Li, Chen, Zhu, Zhang, Luo,
  Zhao, and Bing]{videollama2}
Zesen Cheng, Sicong Leng, Hang Zhang, Yifei Xin, Xin Li, Guanzheng Chen,
  Yongxin Zhu, Wenqi Zhang, Ziyang Luo, Deli Zhao, and Lidong Bing.
\newblock {VideoLLaMA 2: Advancing Spatial-Temporal Modeling and Audio
  Understanding in Video-LLMs}.
\newblock arXiv preprint arXiv:2406.07476, 2024.

\bibitem[{Core Team} et~al.(2026){Core Team}, Qiao, Hua, Ou, Yue, Jiang, Huang,
  Chen, Zheng, Xu, et~al.]{mimov26}
{Core Team}, Zongming Qiao, Ziyue Hua, Zirui Ou, Zihao Yue, Zihan Jiang, Zhuo
  Huang, Zhiyang Chen, Zhixian Zheng, Zhipeng Xu, et~al.
\newblock {MiMo-V2.6: Scaling Reinforcement Learning Towards Self-Improvement}.
\newblock arXiv preprint arXiv:2610.11959, 2026.

\bibitem[Fu et~al.(2024)Fu, Lin, Long, Shen, Dai, Zhao, Zhang, Dong, Li, Wang,
  et~al.]{vita}
Chaoyou Fu, Haojia Lin, Zuwei Long, Yunhang Shen, Yuhang Dai, Meng Zhao, Yi-Fan
  Zhang, Shaoqi Dong, Yangze Li, Xiong Wang, et~al.
\newblock {VITA: Towards Open-Source Interactive Omni Multimodal LLM}.
\newblock arXiv preprint arXiv:2408.05211, 2024.

\bibitem[Gong et~al.(2024)Gong, Feng, Li, Wang, Cheng, Yang, Han, Wang, Bai,
  Yang, and Yue]{avodyssey}
Kaixiong Gong, Kaituo Feng, Bohao Li, Yibing Wang, Mofan Cheng, Shijia Yang,
  Jiaming Han, Benyou Wang, Yutong Bai, Zhuoran Yang, and Xiangyu Yue.
\newblock {AV-Odyssey Bench}: Can your multimodal {LLMs} really understand
  audio-visual information?
\newblock \emph{arXiv preprint arXiv:2412.02611}, 2024.

\bibitem[{Google DeepMind}(2026)]{gemma4card}
{Google DeepMind}.
\newblock {Gemma 4 12B-IT}.
\newblock Official model card, 2026.

\bibitem[Hong et~al.(2026)Hong, Yan, Cai, Jiang, Hu, and Xie]{worldsense}
Jack Hong, Shilin Yan, Jiayin Cai, Xiaolong Jiang, Yao Hu, and Weidi Xie.
\newblock {WorldSense}: Evaluating real-world omnimodal understanding for
  multimodal {LLMs}.
\newblock In \emph{The Fourteenth International Conference on Learning
  Representations}, 2026.

\bibitem[Hsieh et~al.(2023)Hsieh, Zhang, Ma, Kembhavi, and Krishna]{sugarcrepe}
Cheng-Yu Hsieh, Jieyu Zhang, Zixian Ma, Aniruddha Kembhavi, and Ranjay Krishna.
\newblock {SugarCrepe: Fixing Hackable Benchmarks for Vision-Language
  Compositionality}.
\newblock arXiv preprint arXiv:2306.14610, 2023.

\bibitem[Hu et~al.(2026{\natexlab{a}})Hu, Zhu, He, Guo, Zhang, Wang, Guo,
  Jiang, Hao, Guo, Zhang, Zhang, Yang, Xu, Zhou, and Lin]{qwen3tts}
Hangrui Hu, Xinfa Zhu, Ting He, Dake Guo, Bin Zhang, Xiong Wang, Zhifang Guo,
  Ziyue Jiang, Hongkun Hao, Zishan Guo, Xinyu Zhang, Pei Zhang, Baosong Yang,
  Jin Xu, Jingren Zhou, and Junyang Lin.
\newblock {Qwen3-TTS Technical Report}.
\newblock \emph{arXiv preprint arXiv:2601.15621}, 2026{\natexlab{a}}.

\bibitem[Hu et~al.(2026{\natexlab{b}})Hu, Yao, Shi, Ye, Guo, Li, Sun, Gong,
  Zhang, Liu, Ma, Liu, Yu, Tian, Wang, Yang, Hu, Shen, Cao, and Yang]{evaomni}
Xiaoxing Hu, Wenxi Yao, Chaoyuan Shi, Ziqi Ye, Xiaorong Guo, Peixuan Li,
  Zhuoran Sun, Ziyang Gong, Peiyuan Zhang, Mingxin Liu, Shuran Ma, Hongbo Liu,
  Xiaomin Yu, Yu Tian, Wentao Wang, Zhenjie Yang, Jian Hu, Yunhang Shen, Haoyu
  Cao, and Xue Yang.
\newblock {EvaOmni}: An evidence-grounded benchmark for audio-visual reasoning.
\newblock \emph{arXiv preprint arXiv:2610.28444}, 2026{\natexlab{b}}.

\bibitem[{Inclusion AI}(2025)]{mingflashomni}
{Inclusion AI}.
\newblock {Ming-flash-omni: A Sparse, Unified Architecture for Multimodal
  Perception and Generation}.
\newblock arXiv preprint arXiv:2510.24821, 2025.

\bibitem[Jiang et~al.(2025)Jiang, Liang, Wang, Dong, Chang, Yu, Du, Liu, and
  Qin]{jiang2025omnisurvey}
Shixin Jiang, Jiafeng Liang, Jiyuan Wang, Xuan Dong, Heng Chang, Weijiang Yu,
  Jinhua Du, Ming Liu, and Bing Qin.
\newblock {From Specific-MLLMs to Omni-MLLMs: A Survey on MLLMs Aligned with
  Multi-modalities}.
\newblock In \emph{Findings of the Association for Computational Linguistics:
  ACL 2025}, pages 8617--8652. Association for Computational Linguistics, 2025.

\bibitem[Jung et~al.(2026)Jung, Jang, Cho, Yoo, and Chung]{ordinalmatching}
Jihoo Jung, Youngjoon Jang, Hyebin Cho, Suho Yoo, and Joon~Son Chung.
\newblock {Uncovering Ordinal-Matching Bias in Audio-Visual LLMs}.
\newblock arXiv preprint arXiv:2609.34223, 2026.

\bibitem[Kiela et~al.(2020)Kiela, Firooz, Mohan, Goswami, Singh, Ringshia, and
  Testuggine]{hatefulmemes}
Douwe Kiela, Hamed Firooz, Aravind Mohan, Vedanuj Goswami, Amanpreet Singh,
  Pratik Ringshia, and Davide Testuggine.
\newblock {The Hateful Memes Challenge: Detecting Hate Speech in Multimodal
  Memes}.
\newblock In \emph{Advances in Neural Information Processing Systems}, 2020.

\bibitem[Kim et~al.(2025)Kim, Oh, Lee, Senocak, Chung, and Oh]{avhbench}
Sung-Bin Kim, Hyun-Bin Oh, JungMok Lee, Arda Senocak, Joon~Son Chung, and
  Tae-Hyun Oh.
\newblock {AVHBench}: A cross-modal hallucination benchmark for audio-visual
  large language models.
\newblock In \emph{The Thirteenth International Conference on Learning
  Representations}, 2025.

\bibitem[Li et~al.(2026{\natexlab{a}})Li, Lu, Cui, Wang, Huang, Jiang, Zhou,
  Wang, and Dang]{separatefirst}
Xuanchen Li, Yuheng Lu, Chenrui Cui, Tianrui Wang, Zikang Huang, Yu Jiang, Long
  Zhou, Longbiao Wang, and Jianwu Dang.
\newblock {Separate First, Fuse Later: Mitigating Cross-Modal Interference in
  Audio-Visual LLMs Reasoning with Modality-Specific Chain-of-Thought}.
\newblock arXiv preprint arXiv:2605.09906, 2026{\natexlab{a}}.

\bibitem[Li et~al.(2024)Li, Ma, Zhang, Yuan, Zhu, Guo, Liang, Liu, Wang, Yang,
  et~al.]{omnibench}
Yizhi Li, Yinghao Ma, Ge Zhang, Ruibin Yuan, Kang Zhu, Hangyu Guo, Yiming
  Liang, Jiaheng Liu, Zekun Wang, Jian Yang, et~al.
\newblock {OmniBench: Towards The Future of Universal Omni-Language Models}.
\newblock arXiv preprint arXiv:2409.15272, 2024.

\bibitem[Li et~al.(2025{\natexlab{a}})Li, Liu, Zhang, Chen, Li, Li, Liu, Ming,
  Dong, Pan, et~al.]{baichuanomni15}
Yadong Li, Jun Liu, Tao Zhang, Song Chen, Tianpeng Li, Zehuan Li, Lijun Liu,
  Lingfeng Ming, Guosheng Dong, Da Pan, et~al.
\newblock {Baichuan-Omni-1.5 Technical Report}.
\newblock arXiv preprint arXiv:2501.15368, 2025{\natexlab{a}}.

\bibitem[Li et~al.(2025{\natexlab{b}})Li, Liu, Li, Zhang, Xu, Chen, Shi, Jiang,
  Wang, Wang, Huang, Zhao, Jiang, Hong, Wang, Tian, Huai, Luo, Luo, Zhang, Hu,
  and Zhang]{li2025multimodalreasoningsurvey}
Yunxin Li, Zhenyu Liu, Zitao Li, Xuanyu Zhang, Zhenran Xu, Xinyu Chen, Haoyuan
  Shi, Shenyuan Jiang, Xintong Wang, Jifang Wang, Shouzheng Huang, Xinping
  Zhao, Borui Jiang, Lanqing Hong, Longyue Wang, Zhuotao Tian, Baoxing Huai,
  Wenhan Luo, Weihua Luo, Zheng Zhang, Baotian Hu, and Min Zhang.
\newblock {Perception, Reason, Think, and Plan: A Survey on Large Multimodal
  Reasoning Models}.
\newblock \emph{arXiv preprint arXiv:2505.04921}, 2025{\natexlab{b}}.

\bibitem[Li et~al.(2026{\natexlab{b}})Li, Wang, Huang, and
  Dong]{evidencenoncommutative}
Zhuoyun Li, Boxuan Wang, Xiaowei Huang, and Yi Dong.
\newblock {Same evidence, different judgments: Evidence noncommutative in
  vision/speech-text conflicts}.
\newblock arXiv preprint arXiv:2609.26986, 2026{\natexlab{b}}.

\bibitem[{NVIDIA}(2026)]{nemotron3nanoomni}
{NVIDIA}.
\newblock {Nemotron 3 Nano Omni: Efficient and Open Multimodal Intelligence}.
\newblock arXiv preprint arXiv:2604.24954, 2026.

\bibitem[{OpenBMB}(2026)]{minicpmo45card}
{OpenBMB}.
\newblock {MiniCPM-o 4.5}.
\newblock Official model card, 2026.

\bibitem[Piczak(2015)]{esc50}
Karol~J. Piczak.
\newblock {ESC: Dataset for Environmental Sound Classification}.
\newblock In \emph{Proceedings of the 23rd ACM International Conference on
  Multimedia}, pages 1015--1018, 2015.

\bibitem[Sakshi et~al.(2024)Sakshi, Tyagi, Kumar, Seth, Selvakumar, Nieto,
  Duraiswami, Ghosh, and Manocha]{mmau}
S Sakshi, Utkarsh Tyagi, Sonal Kumar, Ashish Seth, Ramaneswaran Selvakumar,
  Oriol Nieto, Ramani Duraiswami, Sreyan Ghosh, and Dinesh Manocha.
\newblock {MMAU: A Massive Multi-Task Audio Understanding and Reasoning
  Benchmark}.
\newblock arXiv preprint arXiv:2410.19168, 2024.

\bibitem[Selvakumar et~al.(2026)Selvakumar, Jayakumar, Sakshi, Ghosh, Gao, and
  Manocha]{seeandhear}
Ramaneswaran Selvakumar, Kaousheik Jayakumar, S Sakshi, Sreyan Ghosh, Ruohan
  Gao, and Dinesh Manocha.
\newblock {Do Audio-Visual Large Language Models Really See and Hear?}
\newblock arXiv preprint arXiv:2604.02605, 2026.

\bibitem[Tang et~al.(2025)Tang, Li, Yang, Zhuang, Sun, Li, Ma, and
  Zhang]{videosalmonn2}
Changli Tang, Yixuan Li, Yudong Yang, Jimin Zhuang, Guangzhi Sun, Wei Li, Zejun
  Ma, and Chao Zhang.
\newblock {video-SALMONN 2: Caption-Enhanced Audio-Visual Large Language
  Models}.
\newblock arXiv preprint arXiv:2506.15220, 2025.

\bibitem[Wang et~al.(2024)Wang, Zou, Lin, Sun, Liu, Zhang, Liu, Aw, and
  Chen]{audiobench}
Bin Wang, Xunlong Zou, Geyu Lin, Shuo Sun, Zhuohan Liu, Wenyu Zhang, Zhengyuan
  Liu, AiTi Aw, and Nancy~F. Chen.
\newblock {AudioBench: A Universal Benchmark for Audio Large Language Models}.
\newblock \emph{arXiv preprint arXiv:2406.16020}, 2024.

\bibitem[Xu et~al.(2025{\natexlab{a}})Xu, Guo, He, Hu, He, Bai, Chen, Wang,
  Fan, Dang, et~al.]{qwen25omni}
Jin Xu, Zhifang Guo, Jinzheng He, Hangrui Hu, Ting He, Shuai Bai, Keqin Chen,
  Jialin Wang, Yang Fan, Kai Dang, et~al.
\newblock {Qwen2.5-Omni Technical Report}.
\newblock arXiv preprint arXiv:2503.20215, 2025{\natexlab{a}}.

\bibitem[Xu et~al.(2025{\natexlab{b}})Xu, Guo, Hu, Chu, Wang, He, Wang, Shi,
  He, Zhu, et~al.]{qwen3omni}
Jin Xu, Zhifang Guo, Hangrui Hu, Yunfei Chu, Xiong Wang, Jinzheng He, Yuxuan
  Wang, Xian Shi, Ting He, Xinfa Zhu, et~al.
\newblock {Qwen3-Omni Technical Report}.
\newblock arXiv preprint arXiv:2509.17765, 2025{\natexlab{b}}.

\bibitem[Yan et~al.(2026)Yan, Cao, Lu, Lin, Zhou, Sun, and
  Han]{beyondtextdominance}
Xinru Yan, Boxi Cao, Yaojie Lu, Hongyu Lin, Weixiang Zhou, Le Sun, and Xianpei
  Han.
\newblock {Beyond Text-Dominance: Understanding Modality Preference of
  Omni-modal Large Language Models}.
\newblock arXiv preprint arXiv:2604.16902, 2026.

\bibitem[Yang et~al.(2024)Yang, Xu, Liu, Chu, Jiang, Zhou, Leng, Lv, Zhao,
  Zhou, and Zhou]{airbench}
Qian Yang, Jin Xu, Wenrui Liu, Yunfei Chu, Ziyue Jiang, Xiaohuan Zhou, Yichong
  Leng, Yuanjun Lv, Zhou Zhao, Chang Zhou, and Jingren Zhou.
\newblock {AIR-Bench: Benchmarking Large Audio-Language Models via Generative
  Comprehension}.
\newblock \emph{arXiv preprint arXiv:2402.07729}, 2024.

\bibitem[Ye et~al.(2025)Ye, Yang, Goel, Huang, Zhu, Su, Lin, Cheng, Wan, Tian,
  et~al.]{omnivinci}
Hanrong Ye, Chao-Han~Huck Yang, Arushi Goel, Wei Huang, Ligeng Zhu, Yuanhang
  Su, Sean Lin, An-Chieh Cheng, Zhen Wan, Jinchuan Tian, et~al.
\newblock {OmniVinci: Enhancing Architecture and Data for Omni-Modal
  Understanding LLM}.
\newblock arXiv preprint arXiv:2510.15870, 2025.

\bibitem[Zhang et~al.(2026)Zhang, Kim, Liu, and Oh]{svhalluc}
Chenshuang Zhang, Kyeong~Seon Kim, Chengxin Liu, and Tae-Hyun Oh.
\newblock {SVHalluc}: Benchmarking speech-vision hallucination in audio-visual
  large language models.
\newblock In \emph{Proceedings of the IEEE/CVF Conference on Computer Vision
  and Pattern Recognition}, pages 25304--25314, 2026.

\bibitem[Zhou et~al.(2026)Zhou, Wang, Wu, and Jiang]{dailyomni}
Ziwei Zhou, Rui Wang, Zuxuan Wu, and Yu-Gang Jiang.
\newblock {Daily-Omni}: Towards audio-visual reasoning with temporal alignment
  across modalities.
\newblock \emph{arXiv preprint arXiv:2505.17862}, 2026.
\newblock Version 2.

\end{thebibliography}
}
\end{document}